\documentclass[journal]{IEEEtran}

\usepackage[caption=false,font=footnotesize]{subfig}
\usepackage{xcolor}
\usepackage{adjustbox}

\usepackage[
    colorlinks=true,
    linkcolor=green,
    citecolor=green,
    urlcolor=green,
    breaklinks=true,
    bookmarks=false
]{hyperref}

\usepackage{orcidlink}

\usepackage{amsmath,amssymb,amsfonts}
\usepackage{bm}

\usepackage{graphicx}
\usepackage{booktabs}
\usepackage{multirow}
\usepackage{threeparttable}
\usepackage{array}
\usepackage{makecell}
\usepackage{tabularx}
\usepackage{stfloats}

\usepackage{xcolor}
\usepackage{cite}
\usepackage{url}
\usepackage{microtype}

\usepackage[caption=false,font=footnotesize]{subfig}

\usepackage{enumitem}

\usepackage[T1]{fontenc}
\usepackage{mathptmx}
\usepackage{graphicx}
\usepackage{tikz}
\usetikzlibrary{arrows.meta,calc,decorations.pathreplacing}

\usepackage{booktabs}
\usepackage{multirow}
\usepackage{xcolor}
\usepackage{adjustbox}

\definecolor{rankone}{RGB}{190,0,0}
\definecolor{ranktwo}{RGB}{0,75,180}
\definecolor{rankthree}{RGB}{0,125,50}

\newcommand{\first}[1]{\textcolor{rankone}{\textbf{#1}}}
\newcommand{\second}[1]{\textcolor{ranktwo}{#1}}
\newcommand{\third}[1]{\textcolor{rankthree}{#1}}

\title{ORBIT-Mamba: Objective-Specific Temporal Representations
and Training-Only Boundary Supervision for Remote Sensing
Change Detection}

\author{
Dineth~Perera\,\orcidlink{0009-0009-1295-2547},
~\IEEEmembership{Student Member,~IEEE},
Thaariq~Firdous\,\orcidlink{0009-0005-6150-2228},
~\IEEEmembership{Student Member,~IEEE},\\
Oshadha~Samarakoon\,\orcidlink{0009-0000-9337-0198},
~\IEEEmembership{Student Member,~IEEE},
Roshan~Godaliyadda\,\orcidlink{0000-0002-3495-481X},
~\IEEEmembership{Senior Member,~IEEE},\\
Vijitha~Herath\,\orcidlink{0000-0002-2094-0716},
~\IEEEmembership{Senior Member,~IEEE},
and~Parakrama~Ekanayake\,\orcidlink{0000-0002-5639-8105},
~\IEEEmembership{Senior Member,~IEEE}%
\thanks{\textit{(Corresponding author: Dineth Perera.)}}%
\thanks{The authors are with the Department of Electrical
and Electronic Engineering, University of Peradeniya,
Peradeniya 20400, Sri Lanka
(e-mail: e21291@eng.pdn.ac.lk;
e21139@eng.pdn.ac.lk;
e21345@eng.pdn.ac.lk;
roshangodd@ee.pdn.ac.lk;
vijitha@ee.pdn.ac.lk;
mpb.ekanayake@ee.pdn.ac.lk).}%
}

\begin{document}

\maketitle

\begin{abstract}

Accurate remote sensing change detection requires coherent
recognition of changed regions and precise localization of
their boundaries. These objectives emphasize different
spatial characteristics and may benefit from different
temporal representations. This paper presents ORBIT-Mamba,
a binary change detection framework that independently
configures temporal representations for region recognition
and boundary localization using a shared visual state-space
encoder. We introduce Differential Region--Boundary
Modulation (D-RBM), which combines residual region
modulation with edge-informed boundary modulation, and
a Weighted Adaptive Receptive Field Feature Pyramid
Network (WARF-FPN), which integrates input-adaptive
receptive fields with weighted multiscale feature fusion.
An auxiliary boundary stream supervises the shared encoder
during training and is removed at inference. We characterize
projection equivalences among temporal operators and
systematically evaluate 49 region--boundary operator
combinations on DSIFN-CD. The region operator accounts
for 66.41\% of the observed variation in test F1.
Controlled experiments across three matched seeds demonstrate
that propagating boundary gradients to the encoder improves
mean changed-class F1 and boundary F1 by 1.39 and 2.08
percentage points, respectively, over detached supervision.
ORBIT-Mamba achieves the highest image-averaged boundary
F1 across four benchmarks among the evaluated methods.
On WHU-CD, it achieves 85.14\% object-level F1 and reduces
mean absolute changed-area error per tile by 40.9\% relative
to the best competing result. These findings demonstrate
the value of objective-specific temporal modeling and
training-only structural supervision for geometrically
accurate change detection.

\end{abstract}
\section{Introduction}
\label{sec:introduction}

\begin{figure}[!t]
    \centering
    \input{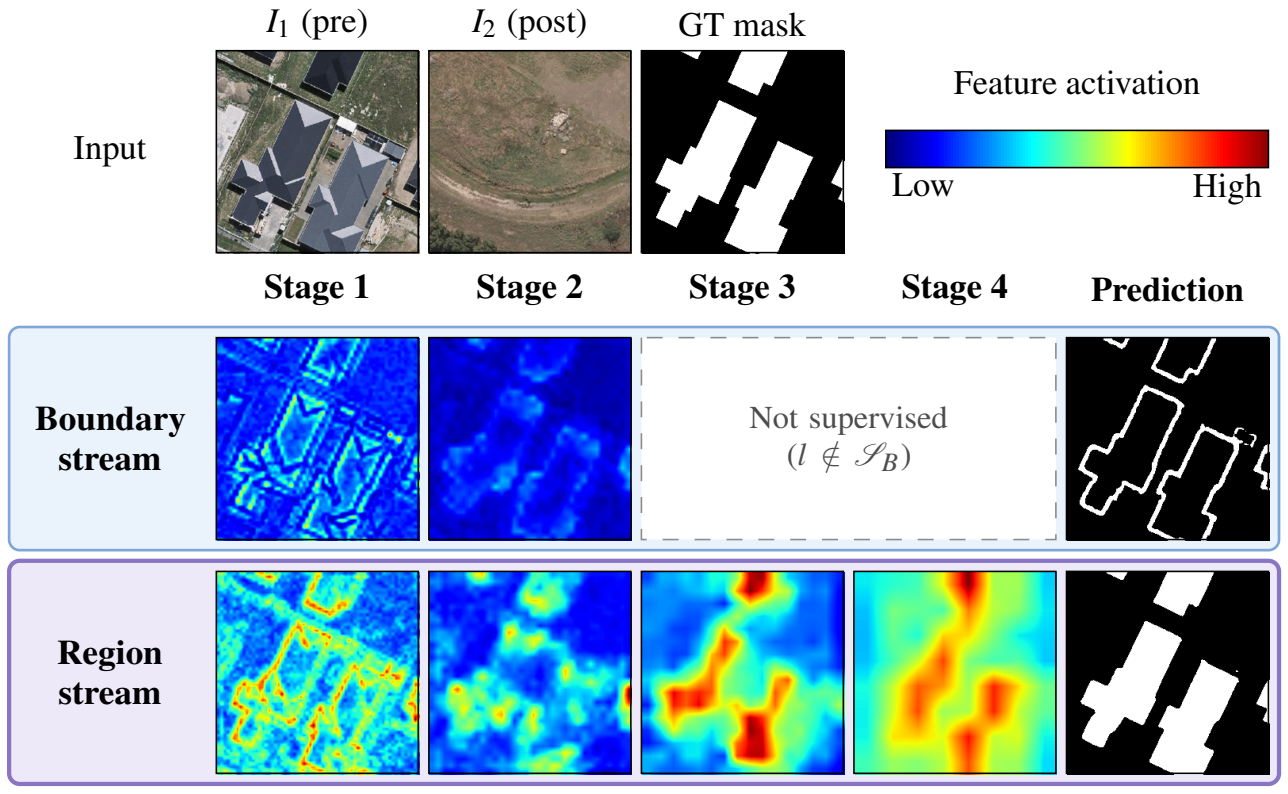}
    \caption{Stage-wise feature activations for one bitemporal image pair. The Boundary stream receives supervision at stages $\mathcal{S}_B=\{1,2\}$ during training. The Region stream uses all four stages to predict the change mask. Only the Region stream is used at inference.}
    \label{fig:hero}
\end{figure}

Consider two buildings constructed on adjacent parcels between
aerial surveys. A narrow strip of false-positive pixels can join
their footprints into a single change object. Placing the same
number of false-positive pixels along the outer edge of one
footprint leaves the two buildings separate. The predictions have identical precision,
recall, F1, and total changed area, yet an analyst compiling a
building inventory would count different numbers of structures.

Remote sensing binary change detection (BCD) maps changes between
observations of the same area. In applications ranging from urban
monitoring to disaster assessment, the geometry of the predicted
mask affects both the identification of individual changes and
the estimation of their extent. A displaced contour, for example,
can bias an area estimate even when the object count is correct.
These distinct consequences motivate evaluating region overlap,
contour agreement, and object correspondence
together~\cite{ye2018accuracy,cai2018accuracy,vanetten2021multitemporal}.

Delineating change requires multiple
spatial scales. A detector needs enough context to recognize a
large roof as a single changed region and enough local detail
to preserve a narrow gap between adjacent roofs. As building sizes vary from
scene to scene, the decoder must balance broad spatial context
with fine detail. This motivates adapting the receptive field
to each image pair before fusing features across scales.

Region recognition and boundary localization may also benefit
from different temporal cues. A small registration error can produce strong
responses along an unchanged roofline. Siamese
networks~\cite{daudt2018fully},
Transformers~\cite{chen2022bit,bandara2022changeformer,zhang2024bifa},
and visual state-space
models~\cite{liu2024vmamba,zhao2024rsmamba,chen2024changemamba}
provide spatial context for interpreting such responses.
For region recognition, paired features retain the appearance
of a roof at both dates. For boundary localization, the spatial
pattern of feature differences can help trace its outline. Absolute
and signed differences encode the magnitude and direction of
feature changes~\cite{li2026cttf}. The relative
value of these cues may vary across objectives and across
cities with different building materials and acquisition
conditions.

Structural cues can guide feature fusion or refine a change
prediction directly~\cite{zhu2023egpnet,hussin2026edgerefnet}.
Our earlier benchmark identified boundary delineation as a
challenge under geographic shift~\cite{11730911}.
In MambaRefine-CD~\cite{11691356}, both streams received a common
temporal descriptor, and boundary features corrected the region
logits at inference. Two questions follow from this design.
How does the choice of temporal descriptor for each stream
affect accuracy under geographic shift? With both descriptors
fixed, does allowing boundary gradients to update the shared
encoder improve the final change mask?

We propose ORBIT-Mamba, a framework
that assigns temporal operators independently to the Region and
Boundary streams. Both streams use features from a shared VMamba-S encoder.
Fig.~\ref{fig:hero} illustrates their spatial responses.
During training, the Boundary loss supervises the two finest
encoder levels using targets derived from the reference change
mask. At inference, the Region stream alone predicts the mask.

Our main contributions are fourfold.
\begin{itemize}
    \item We introduce Differential Region--Boundary Modulation
    (D-RBM) to process the temporal descriptors of the two
    streams. The Region stream uses bounded residual gating,
    while the Boundary stream combines Sobel gradients with
    learned edge responses to gate features near spatial
    transitions.

    \item We develop a Weighted Adaptive Receptive Field Feature
    Pyramid Network (WARF-FPN) for Region decoding. It retains
    dense local sampling at the finest level, weights dilated
    convolutions according to the input at the three coarser
    levels, and fuses all four levels through learned
    top-down weights.

    \item We show that appending the signed difference to paired
    features preserves the family of linear $1\times1$ projections.
    We evaluate all 49 pairings of seven temporal operators
    on DSIFN-CD. The Region operator accounts for
    66.41\% of the observed variation in test F1 across the
    49 pairs. We track rankings in the held-out
    city of Xi'an and under source-only transfer to SYSU-CD
    and LEVIR-CD+.

    \item We isolate the effect of boundary gradients on the
    shared encoder by comparing inactive, detached, and connected
    supervision with the same inference architecture. Across
    three matched seeds on DSIFN-CD, connected supervision
    improves mean changed-class F1 by 1.39 percentage points
    and mean boundary F1 (BF1) by 2.08 percentage points
    over detached supervision.
\end{itemize}

We evaluate F1 and BF1 on four benchmarks.
On the two building benchmarks, we also assess whether the
predicted masks preserve individual change objects and their
aggregate area. On WHU-CD, ORBIT-Mamba achieves 85.14\%
object-level F1 and reduces mean absolute error in changed area
per tile by 40.9\% relative to the best competing method
on this measure.
\section{Related Work}
\label{sec:related_work}

\subsection{Bi-Temporal Feature Comparison}
\label{subsec:related_temporal}

Early fusion compares observations at the input, whereas
Siamese networks compare features in a shared channel
space~\cite{daudt2018fully}. Dense skip connections in
SNUNet-CD~\cite{fang2022snunet} preserve fine detail across
scales. These connections help localize changes when successive
downsampling would otherwise obscure narrow gaps between
structures.

BIT and ChangeFormer use semantic tokens and hierarchical
features to interpret local differences in a wider spatial
context~\cite{chen2022bit,bandara2022changeformer}. BiFA,
CTD-Former, and PT-Former address correspondence through alignment,
cross-temporal relations, and positional information,
respectively~\cite{zhang2024bifa,zhang2023ctdformer,liu2024ptformer}.
ELGC-Net combines local and global context~\cite{noman2024elgc},
while SChanger enforces spatial consistency in Siamese change
learning~\cite{zhou2025schanger}.
These approaches address a common ambiguity in high-resolution
imagery. A local displacement can create a pair of strong edge
responses even when the same structure is present at both dates.

\subsection{Visual State-Space Models}
\label{subsec:related_ssm}

VMamba extends selective scanning to images~\cite{liu2024vmamba}.
RS-Mamba applies it to remote sensing, and ChangeMamba models
dependencies across space and time~\cite{zhao2024rsmamba,chen2024changemamba}.
In this setting, the spatial range of an operation and the point
at which the two observations interact are separate design choices.
A scan over one image can relate distant parts of a large building.
A comparison across dates determines which of those parts changed.

ConMamba, CDMamba, and Hybrid-MambaCD combine state-space
processing with convolution or iterative local and global
fusion~\cite{dong2024conmamba,zhang2025cdmamba,feng2025hybridmambacd}.
CD-STMamba models temporal interactions during encoding and
decoding~\cite{liu2025cdstmamba}, CD-Lamba adapts the scan
to local and cross-temporal relationships~\cite{wu2026cdlamba},
and SAM-Mamba incorporates pretrained segmentation
features~\cite{li2025sammamba}.

In ORBIT-Mamba, temporal comparison follows feature extraction
at each level. This placement lets us vary the evidence supplied
to either objective while holding the encoder architecture and
spatial hierarchy fixed.

\subsection{Temporal Evidence for Each Objective}
\label{subsec:related_evidence}

CTTF fuses complementary temporal differences~\cite{li2026cttf}.
Other approaches enhance differences across scales~\cite{sun2025deifmamba},
align feature levels~\cite{huang2025msa}, or combine spatial
and frequency information~\cite{wang2025rdsf,xing2025femcd,guo2026fsmamba}.
Mamba-CD refines change regions through attention and recursive
context modeling~\cite{peng2026mambacd}.

A simple example clarifies what these representations preserve.
For activations $a$ and $b$, the pairs $(a,b)$ and $(a+c,b+c)$
have identical signed and absolute differences for any common
offset $c$. Differencing removes this offset whether it represents
a nuisance or useful scene context. Conversely, appending $b-a$
to $(a,b)$ gives a linear projection another way to express a
contrast already available from the pair.

The same descriptor can serve two distinct roles. In the Region
stream it supplies the evidence decoded into the change mask.
In the Boundary stream it shapes the training signal received
by the encoder. We vary the descriptors independently and
identify which choices preserve the family of functions
represented by the initial projection.

\subsection{Boundary Supervision and Prediction}
\label{subsec:related_boundary}

CGNet uses coarse change predictions to guide multiscale
fusion~\cite{han2023cgnet}, while UAFDcd separates shared and
differential features and models uncertainty near class
boundaries~\cite{wang2026uafdcd}. Table~\ref{tab:structural_roles}
compares how structural cues enter learning and prediction.

\begin{table*}[!t]
\centering
\caption{Structural information in segmentation and change detection.}
\label{tab:structural_roles}
\footnotesize
\begin{tabular}{@{}lll@{}}
\toprule
Method & Structural evidence & Role in the detector \\
\midrule
STDC-Seg~\cite{fan2021rethinking} & Label-derived detail targets & Supervises early features during training \\
EGPNet~\cite{zhu2023egpnet} & Bi-temporal and difference features & Guides change features using edges \\
EdgeRefNet~\cite{hussin2026edgerefnet} & Edge and semantic features & Couples streams through cross-attention \\
EASM~\cite{chen2026maskededge} & Image edges & Guides masked reconstruction \\
MambaRefine-CD~\cite{11691356} & Shared descriptor and Sobel responses & Supervises features and corrects region logits \\
\textbf{ORBIT-Mamba} & Separate operator choices and mask boundaries & Updates the shared encoder during training \\
\bottomrule
\end{tabular}
\end{table*}

Multilevel edge supervision~\cite{xie2015hed} and training-only
detail heads~\cite{fan2021rethinking} show how intermediate
features can learn spatial structure. EASM uses image edges
to select regions for masked reconstruction~\cite{chen2026maskededge}.
For BCD, the source of supervision matters. A ridge inside an
unchanged roof can be a prominent image edge even though it
lies outside the boundary of any annotated change.

ORBIT-Mamba derives its target from the change mask and controls
whether the resulting gradients reach the encoder. Unlike
MambaRefine-CD~\cite{11691356}, its Region decoder receives
no boundary features at inference. The detached control
keeps the auxiliary prediction task active while preventing
it from updating the shared encoder. This comparison separates
the contribution of the gradient path from the choice of
temporal input.

\subsection{Contours, Objects, and Changed Area}
\label{subsec:related_geometry}

Boundary IoU measures overlap near contours~\cite{cheng2021boundary}.
Matching boundaries at several tolerances further distinguishes
precise alignment from agreement at larger displacements.
When unchanged tiles are common, suppressing false alarms can
raise image-averaged BF1. We therefore also measure BF1 on
tiles containing reference changes. This average includes tiles
on which the detector misses every annotated change.

Object-based assessment relates pixel errors to spatial
correspondence and area~\cite{ye2018accuracy,cai2018accuracy}.
SpaceNet~7 matches building footprints across dates to track
construction~\cite{vanetten2021multitemporal}. For binary change
masks, we match connected components within each tile. One-to-one
matching penalizes merges and splits even when their effect on
total changed area is small. Conversely, a systematic
outward displacement of matched contours can bias the area
estimate while preserving the count. We measure both matched
overlap and absolute area error to distinguish these outcomes.
\begin{figure*}[!t]
  \centering
  \input{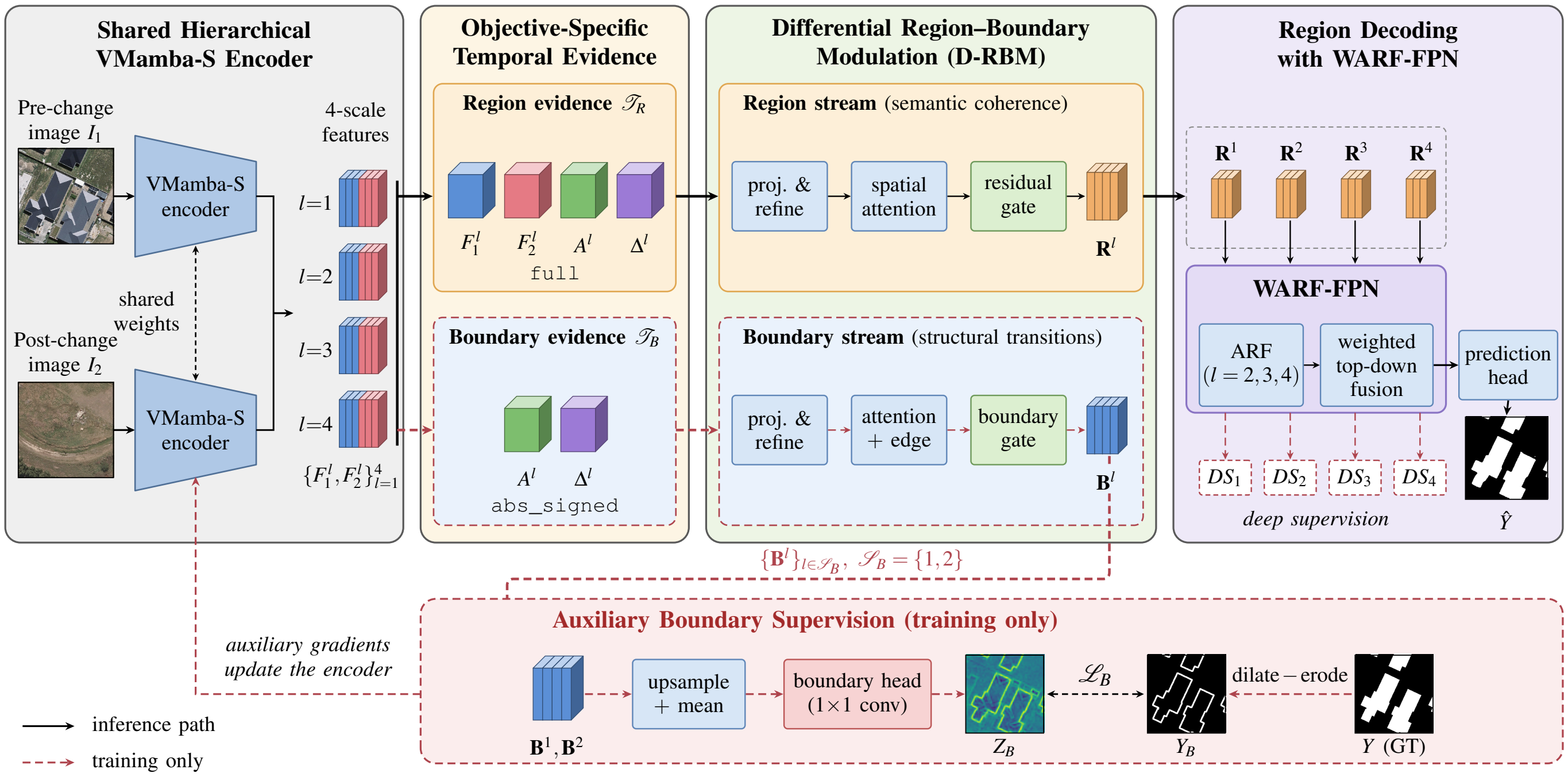}
  \caption{Overall architecture of ORBIT-Mamba. A shared-weight encoder
  extracts four-scale bi-temporal features. Independently selected operators
  construct Region (\texttt{full}) and Boundary (\texttt{abs\_signed}) evidence,
  which D-RBM processes in separate streams. Region features $\mathbf{R}^l$ are
  decoded by WARF-FPN into the change map $\hat{Y}$. Boundary features at the
  supervised levels $\mathcal{S}_B=\{1,2\}$ are upsampled, averaged and mapped
  to boundary logits $Z_B$ by a $1\times1$ convolution, supervised by the
  morphological target $Y_B$ derived from the reference mask; the loss
  $\mathcal{L}_B$ back-propagates into the shared encoder. Dashed red paths
  (Boundary stream, boundary head and deep-supervision heads) are used only
  during training.}
  \label{fig:overall_architecture}
\end{figure*}

\section{Methodology}
\label{sec:methodology}

\subsection{Problem Formulation}
\label{subsec:method_overview}

Given coregistered images $\mathbf I_1,\mathbf I_2\in
\mathbb R^{3\times H\times W}$, ORBIT-Mamba estimates the
binary change mask $\hat{\mathbf Y}$. In the reference mask
$\mathbf Y\in\{0,1\}^{H\times W}$, one denotes change.
The Region stream learns the full mask and the auxiliary Boundary
stream learns its transitions (Fig.~\ref{fig:overall_architecture}).
The streams share an encoder but have separate temporal inputs,
modulation parameters, and heads. Only the Region stream
produces the final logits $\mathbf Z$. Let $\mathcal E$,
$\mathcal T_R$, $\mathcal M_R$, and $\mathcal D_R$ denote the
encoder, Region temporal operator, modulation, and decoder,
respectively. The forward path is
\[
 \mathbf Z=(\mathcal D_R\circ\mathcal M_R)
 \bigl(\mathcal T_R(\mathcal E(\mathbf I_1),
                         \mathcal E(\mathbf I_2))\bigr).
\]
Boundary supervision influences this computation through the
encoder parameters learned during training.

\subsection{Shared Encoder}
\label{subsec:encoder}

An ImageNet-pretrained VMamba-S encoder~\cite{liu2024vmamba}
maps both dates into a common feature space,
\begin{equation}
 \{\mathbf F_t^l\}_{l=1}^{4}=\mathcal E(\mathbf I_t),
 \qquad t\in\{1,2\}.
 \label{eq:shared_encoder}
\end{equation}
At level $l$, $\mathbf F_t^l$ has $C^l$ channels and spatial
size $H/s_l\times W/s_l$. The four strides are $(4,8,16,32)$
and the corresponding widths are $(96,192,384,768)$.
The Region stream uses all four levels. The Boundary stream uses
the two finest levels, $\mathcal S_B=\{1,2\}$, to retain local
detail and supervise features passed to deeper stages. For $256\times256$
inputs, these maps have spatial resolutions of $64\times64$
and $32\times32$, respectively.

\subsection{Objective-Conditioned Temporal Evidence}
\label{subsec:operator_conditioning}

\subsubsection{Temporal operators}
At each level we compute the signed difference and its elementwise magnitude,
\begin{equation}
 \boldsymbol\Delta^l=\mathbf F_2^l-\mathbf F_1^l,\qquad
 \mathbf A^l=|\boldsymbol\Delta^l|.
 \label{eq:temporal_differences}
\end{equation}
Both differences cancel any feature offset common to the two
dates. Only the absolute difference (AD) in
Table~\ref{tab:temporal_operators} is invariant to date reversal
for arbitrary inputs. A predictor can still learn the same
label for both orders from an order-sensitive descriptor.
Paired features retain the appearance information shared across dates.

\begin{table}[!t]
\centering
\caption{Temporal operators for the Region and Boundary streams.
Width is expressed in multiples of the encoder width $C^l$.
Brackets denote channel-wise concatenation.}
\label{tab:temporal_operators}
\footnotesize
\setlength{\tabcolsep}{3pt}
\renewcommand{\arraystretch}{1.10}
\begin{tabular}{@{}llcc@{}}
\toprule
ID & Operator & Representation & Width \\
\midrule
AD & abs\_diff & $\mathbf{A}^l$ & $1$ \\
FP & feature\_pair & $[\mathbf{F}_1^l,\mathbf{F}_2^l]$ & $2$ \\
SD & signed\_diff & $\boldsymbol{\Delta}^l$ & $1$ \\
FA & features\_abs & $[\mathbf{F}_1^l,\mathbf{F}_2^l,\mathbf{A}^l]$ & $3$ \\
AS & abs\_signed & $[\mathbf{A}^l,\boldsymbol{\Delta}^l]$ & $2$ \\
FS & features\_signed &
$[\mathbf{F}_1^l,\mathbf{F}_2^l,\boldsymbol{\Delta}^l]$ & $3$ \\
FULL & full &
$[\mathbf{F}_1^l,\mathbf{F}_2^l,\mathbf{A}^l,\boldsymbol{\Delta}^l]$ & $4$ \\
\bottomrule
\end{tabular}
\end{table}

\subsubsection{Assignment to the two objectives}
Each stream $q$ uses one operator $o_q$ at all its participating
levels, with independent projection weights even when the
descriptors coincide,
\begin{equation}
 \mathbf X_q^l=\mathcal T_{o_q}(\mathbf F_1^l,\mathbf F_2^l),
 \qquad q\in\{R,B\}.
 \label{eq:region_boundary_operators}
\end{equation}
Of the 49 ordered pairs, seven use a common descriptor and
42 use different descriptors. Selection by DSIFN-CD validation
F1 (Sec.~\ref{sec:operator_analysis}) gives
\begin{equation}
 o_R=\mathrm{full},\qquad o_B=\mathrm{abs\_signed}.
 \label{eq:final_operators}
\end{equation}
Thus the Region input contains both feature maps and both
differences, while the Boundary input contains only the
differences (Fig.~\ref{fig:operator_drbm}(a)).

\subsubsection{Equivalent projections}
At one location, the initial unrestricted $1\times1$ projection
of FS can be written, omitting the common bias, as
\[
\begin{aligned}
 &\mathbf W_1\mathbf f_1+\mathbf W_2\mathbf f_2
   +\mathbf W_3(\mathbf f_2-\mathbf f_1)\\
 &\quad=(\mathbf W_1-\mathbf W_3)\mathbf f_1+
          (\mathbf W_2+\mathbf W_3)\mathbf f_2 .
\end{aligned}
\]
This is an FP projection. Conversely, $\mathbf W_3=\mathbf0$
recovers any FP projection. Holding the absolute-difference
weights fixed gives the same equivalence for FULL and FA.
Writing $\mathcal H_o$ for the family of projected functions
at fixed output width, we obtain
\[
 \mathcal H_{\rm FS}=\mathcal H_{\rm FP},\qquad
 \mathcal H_{\rm FULL}=\mathcal H_{\rm FA}.
\]
Matching the preactivations also matches the inputs to subsequent
normalization and nonlinearities. The absolute difference plays a
distinct role since a single linear map cannot recover an absolute
value over arbitrary signed inputs.

\subsubsection{Parameterization}
For effective weights $\mathbf U,\mathbf V$, every triple
$(\mathbf U+\mathbf Q,\mathbf V-\mathbf Q,\mathbf Q)$ yields
the same projection. Its squared parameter norm satisfies
\[
\begin{aligned}
 P(\mathbf Q)&=\|\mathbf U+\mathbf Q\|_F^2+
 \|\mathbf V-\mathbf Q\|_F^2+\|\mathbf Q\|_F^2,\\
 \min_{\mathbf Q}P&=\|\mathbf U\|_F^2+\|\mathbf V\|_F^2
 -\tfrac13\|\mathbf U-\mathbf V\|_F^2 .
\end{aligned}
\]
The minimum occurs at $\mathbf Q=(\mathbf V-\mathbf U)/3$.
Adding the signed difference can therefore lower the minimum
weight norm while preserving the projection family. The training
trajectory also depends on initialization, adaptive updates,
and weight decay.

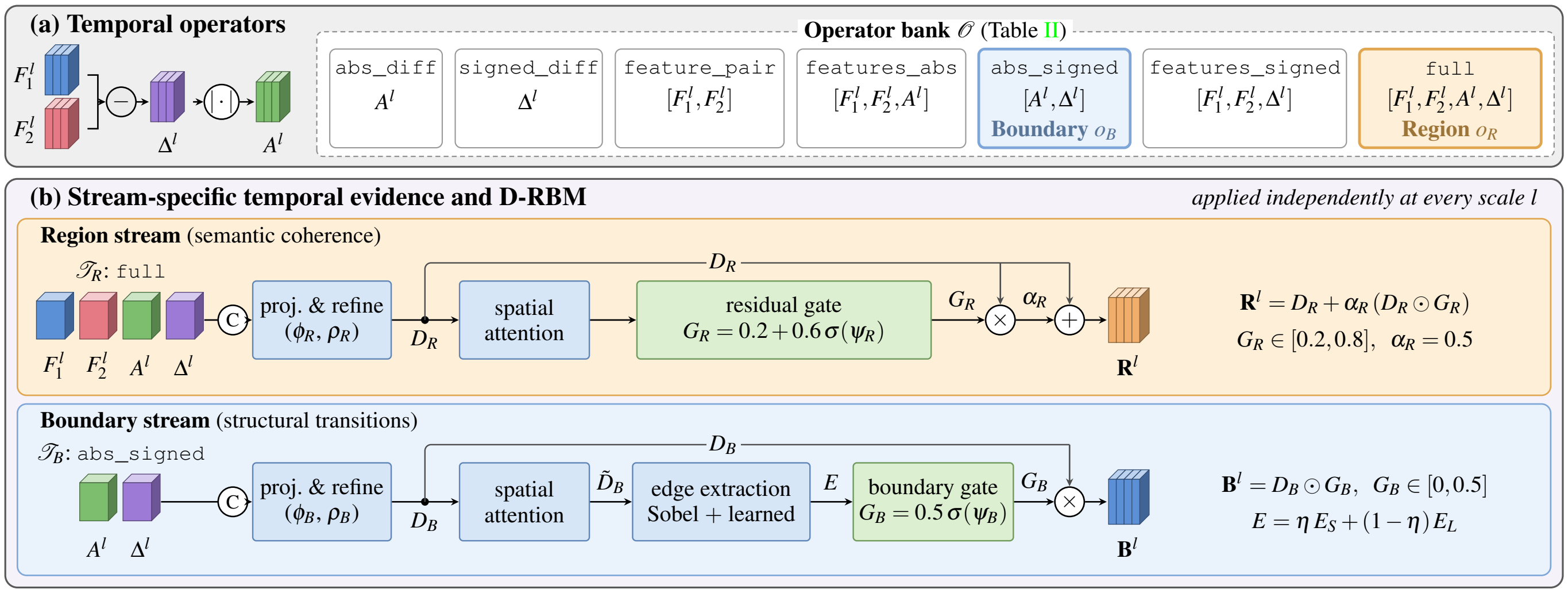
\begin{figure*}[!t]
  \centering
%

\usetikzlibrary{arrows.meta}
 
\newcommand{\fsTitle}{\fontsize{8.5}{10}\selectfont\bfseries}
\newcommand{\fsBody}{\fontsize{7.5}{8.8}\selectfont}
\newcommand{\fsBlk}{\fontsize{7.5}{8.4}\selectfont}
\newcommand{\fsTT}{\fontsize{7}{8}\selectfont}
 
\definecolor{fBlue}{HTML}{5B8FD6}    \definecolor{fRed}{HTML}{E57A84}
\definecolor{fGreen}{HTML}{7DBE6E}   \definecolor{fPurple}{HTML}{9C7AD6}
\definecolor{fOrange}{HTML}{F0AE6A}
\definecolor{blkFill}{HTML}{D7E6F6}  \definecolor{blkDraw}{HTML}{5F86B8}
\definecolor{gateFill}{HTML}{DCEFD0} \definecolor{gateDraw}{HTML}{6E9A5B}
\definecolor{pOne}{HTML}{EFEFEF}     \definecolor{pTwo}{HTML}{F5F2FA}
\definecolor{regFill}{HTML}{FDEFD8}  \definecolor{regDraw}{HTML}{E0A650}
\definecolor{bndFill}{HTML}{EAF2FC}  \definecolor{bndDraw}{HTML}{7EA6D8}
 
\newcommand{\cube}[6]{%
  \filldraw[fill=#6!40!white, draw=#6!55!black, line width=0.25pt, line join=round]
    (#1,#2+#4) -- ++(#5,#5) -- ++(#3,0) -- ++(-#5,-#5) -- cycle;
  \filldraw[fill=#6!70!black, draw=#6!55!black, line width=0.25pt, line join=round]
    (#1+#3,#2) -- ++(#5,#5) -- ++(0,#4) -- ++(-#5,-#5) -- cycle;
  \filldraw[fill=#6, draw=#6!55!black, line width=0.25pt] (#1,#2) rectangle ++(#3,#4);}
\newcommand{\stack}[7]{%
  \foreach \cc [count=\ii from 0] in {#7}{\cube{#1+\ii*#3}{#2}{#4}{#5}{#6}{\cc}}}
\newcommand{\opbox}[8]{%
  \colorlet{opc}{#6}%
  \filldraw[rounded corners=2pt, line width=#7, fill=#5, draw=#6] (#1,51.2) rectangle (#2,62.6);
  \node[font=\fsTT] at ({(#1+#2)/2},60.4) {\texttt{#3}};
  \node at ({(#1+#2)/2},56.8) {#4};
  \node[font=\fsBody\bfseries, text=opc!70!black] at ({(#1+#2)/2},53.2) {#8};}
 
\begin{adjustbox}{width=\linewidth}%
\begin{tikzpicture}[x=1mm, y=1mm, font=\fsBody,
  tarr/.style  ={-{Stealth[length=2.6pt,width=2.4pt]}, line width=0.5pt},
  panel/.style ={draw=black!65, line width=0.6pt, rounded corners=4pt},
  sub/.style   ={line width=0.5pt, rounded corners=3pt},
  blk/.style   ={draw=blkDraw, fill=blkFill, line width=0.45pt,
                 rounded corners=1.2pt, align=center, font=\fsBlk,
                 minimum height=9mm, inner sep=0.5pt},
  gate/.style  ={blk, draw=gateDraw, fill=gateFill},
  op/.style    ={circle, draw, line width=0.5pt, fill=white, inner sep=0pt,
                 minimum size=3.4mm},
  skip/.style  ={line width=0.45pt, black!70, rounded corners=2pt},
]
\useasboundingbox (0,0) rectangle (182,68);
 
\filldraw[panel, fill=pOne] (1,49) rectangle (181,67.6);
\node[font=\fsTitle, anchor=west] at (2.6,65.3) {(a) Temporal operators};
 
\node at (3.3,59.5) {$F_1^l$};
\stack{5.6}{57.3}{0.9}{0.9}{4.6}{1.2}{fBlue,fBlue,fBlue}
\node at (3.3,53.3) {$F_2^l$};
\stack{5.6}{51.1}{0.9}{0.9}{4.6}{1.2}{fRed,fRed,fRed}
\draw[line width=0.5pt] (10.5,59.6) -- (11.7,59.6) -- (11.7,53.4) -- (10.5,53.4);
\draw[tarr] (11.7,56.5) -- (12.6,56.5);
\node[op, fill=black!8] (minus) at (14.4,56.5) {$-$};
\draw[tarr] (minus.east) -- (17.6,56.5);
\stack{17.8}{54.2}{0.9}{0.9}{4.6}{1.2}{fPurple,fPurple,fPurple}
\node at (19.9,51.8) {$\Delta^l$};
\draw[tarr] (22.7,56.5) -- (23.9,56.5);
\node[op, minimum size=4mm] (abs) at (26,56.5) {$|\cdot|$};
\draw[tarr] (abs.east) -- (29.8,56.5);
\stack{30}{54.2}{0.9}{0.9}{4.6}{1.2}{fGreen,fGreen,fGreen}
\node at (32.1,51.8) {$A^l$};
 
\draw[draw=black!45, fill=white, line width=0.4pt, rounded corners=2pt,
      dash pattern=on 1.6pt off 1.1pt] (37,50.2) rectangle (180,64.6);
\node[fill=white, inner xsep=2pt, inner ysep=0.5pt] at (108.5,64.6)
  {\textbf{Operator bank} $\mathcal{O}$ (Table~\ref{tab:temporal_operators})};
\opbox{38.5}{51.5}{abs\_diff}{$A^l$}{white}{black!40}{0.4pt}{}
\opbox{53}{70}{signed\_diff}{$\Delta^l$}{white}{black!40}{0.4pt}{}
\opbox{71.5}{91}{feature\_pair}{$[F_1^l,F_2^l]$}{white}{black!40}{0.4pt}{}
\opbox{92.5}{112}{features\_abs}{$[F_1^l,F_2^l,A^l]$}{white}{black!40}{0.4pt}{}
\opbox{113.5}{131}{abs\_signed}{$[A^l,\Delta^l]$}{bndFill}{bndDraw}{0.9pt}{Boundary $o_B$}
\opbox{132.5}{156}{features\_signed}{$[F_1^l,F_2^l,\Delta^l]$}{white}{black!40}{0.4pt}{}
\opbox{157.5}{178.5}{full}{$[F_1^l,F_2^l,A^l,\Delta^l]$}{regFill}{regDraw}{0.9pt}{Region $o_R$}
 
\def\yR{31.3}  
\def\yB{10.3}  
 
\filldraw[panel, fill=pTwo] (1,0.4) rectangle (181,47.6);
\node[font=\fsTitle, anchor=west] at (2.6,45.3)
  {(b) Stream-specific temporal evidence and D-RBM};
\node[font=\fsBody\itshape, anchor=east] at (179.4,45.3)
  {applied independently at every scale $l$};
 
\filldraw[sub, fill=regFill, draw=regDraw] (2.4,22.6) rectangle (179.6,43);
\node[anchor=west] at (3.8,40.9) {\textbf{Region stream} (semantic coherence)};
 
\node at (14.3,\yR+5.6) {$\mathcal{T}_R$: \texttt{\fsTT full}};
\foreach \xx/\cl/\lb in {4.6/fBlue/{F_1^l}, 9.6/fRed/{F_2^l},
                         14.6/fGreen/{A^l}, 19.6/fPurple/{\Delta^l}}{%
  \cube{\xx}{\yR-2.2}{3.3}{4.4}{1}{\cl}
  \node at (\xx+2.1,\yR-5.2) {$\lb$};
}
\draw[line width=0.5pt] (24,\yR) -- (25.6,\yR);
\node[op] (cR) at (27.3,\yR) {\fontsize{6.5}{7}\selectfont C};
\node[blk, minimum width=16mm] (r1) at (37.6,\yR) {proj.\ \& refine\\($\phi_R$, $\rho_R$)};
\draw[tarr] (cR) -- (r1);
\node[blk, minimum width=15mm] (r2) at (61,\yR) {spatial\\attention};
\draw[tarr] (r1.east) -- (r2.west);
\fill (49.5,\yR) circle[radius=0.45];
\node at (49.5,\yR-2.3) {$D_R$};
\node[gate, minimum width=34mm] (r3) at (91,\yR)
  {residual gate\\$G_R=0.2+0.6\,\sigma(\psi_R)$};
\draw[tarr] (r2) -- (r3);
\node[op] (mulR) at (116,\yR) {$\times$};
\node[op] (addR) at (124,\yR) {$+$};
\draw[tarr] (r3.east) -- (mulR.west);
\node at (111.6,\yR+2.3) {$G_R$};
\draw[tarr] (mulR.east) -- (addR.west);
\node at (120,\yR+2.3) {$\alpha_R$};
\draw[skip] (49.5,\yR) -- (49.5,\yR+6.6) -- (124,\yR+6.6);
\draw[tarr, black!70] (116,\yR+6.6) -- (mulR.north);
\draw[tarr, black!70] (124,\yR+6.6) -- (addR.north);
\node[fill=regFill, inner sep=1pt] at (84,\yR+6.6) {$D_R$};
\draw[tarr] (addR.east) -- (128.3,\yR);
\stack{128.5}{\yR-2.6}{0.9}{0.9}{5.2}{1.1}{fOrange,fOrange,fOrange,fOrange}
\node at (130.8,\yR-5.2) {$\mathbf{R}^l$};
\node at (157,\yR+2) {$\mathbf{R}^l=D_R+\alpha_R\,(D_R\odot G_R)$};
\node at (157,\yR-2.4) {$G_R\in[0.2,0.8],\ \ \alpha_R=0.5$};
 
\filldraw[sub, fill=bndFill, draw=bndDraw] (2.4,1.8) rectangle (179.6,21.6);
\node[anchor=west] at (3.8,19.5) {\textbf{Boundary stream} (structural transitions)};
 
\node at (14.3,\yB+5.6) {$\mathcal{T}_B$: \texttt{\fsTT abs\_signed}};
\foreach \xx/\cl/\lb in {9.6/fGreen/{A^l}, 14.6/fPurple/{\Delta^l}}{%
  \cube{\xx}{\yB-2.2}{3.3}{4.4}{1}{\cl}
  \node at (\xx+2.1,\yB-5.2) {$\lb$};
}
\draw[line width=0.5pt] (19,\yB) -- (25.6,\yB);
\node[op] (cB) at (27.3,\yB) {\fontsize{6.5}{7}\selectfont C};
\node[blk, minimum width=16mm] (b1) at (37.6,\yB) {proj.\ \& refine\\($\phi_B$, $\rho_B$)};
\draw[tarr] (cB) -- (b1);
\node[blk, minimum width=15mm] (b2) at (61,\yB) {spatial\\attention};
\draw[tarr] (b1.east) -- (b2.west);
\fill (49.5,\yB) circle[radius=0.45];
\node at (49.5,\yB-2.3) {$D_B$};
\node[blk, minimum width=20.5mm] (b3) at (83.75,\yB) {edge extraction\\Sobel $+$ learned};
\draw[tarr] (b2) -- (b3);
\node at (71,\yB+2.3) {$\tilde D_B$};
\node[gate, minimum width=18.5mm] (b4) at (108.25,\yB) {boundary gate\\$G_B=0.5\,\sigma(\psi_B)$};
\draw[tarr] (b3) -- (b4);
\node at (96.5,\yB+2.3) {$E$};
\node[op] (mulB) at (124,\yB) {$\times$};
\draw[tarr] (b4.east) -- (mulB.west);
\node at (120,\yB+2.3) {$G_B$};
\draw[skip] (49.5,\yB) -- (49.5,\yB+6.6) -- (124,\yB+6.6);
\draw[tarr, black!70] (124,\yB+6.6) -- (mulB.north);
\node[fill=bndFill, inner sep=1pt] at (84,\yB+6.6) {$D_B$};
\draw[tarr] (mulB.east) -- (128.3,\yB);
\stack{128.5}{\yB-2.6}{0.9}{0.9}{5.2}{1.1}{fBlue,fBlue,fBlue,fBlue}
\node at (130.8,\yB-5.2) {$\mathbf{B}^l$};
\node at (157,\yB+2) {$\mathbf{B}^l=D_B\odot G_B,\ \ G_B\in[0,0.5]$};
\node at (157,\yB-2.4) {$E=\eta\,E_S+(1-\eta)\,E_L$};
 
\end{tikzpicture}%
\end{adjustbox}
 
  \caption{Operator-conditioned temporal evidence and D-RBM. (a) Temporal
  differences and the candidate operator bank $\mathcal{O}$; OP1 assigns
  \texttt{full} to the Region stream and \texttt{abs\_signed} to the Boundary
  stream. (b) Each stream projects ($\phi$) and refines ($\rho$) its evidence
  and applies spatial attention. The Region stream derives a residual gate
  $G_R\in[0.2,0.8]$ and applies it to $D_R$. The Boundary stream fuses Sobel
  and learned edge responses with a per-sample coefficient $\eta$, and applies
  an attenuating gate $G_B\in[0,0.5]$ to $D_B$.}
  \label{fig:operator_drbm}
\end{figure*}

\subsection{Differential Region--Boundary Modulation}
\label{subsec:drbm}

Differential Region--Boundary Modulation (D-RBM) processes
each stream independently (Fig.~\ref{fig:operator_drbm}(b)).
At level $l$,
\begin{equation}
 \mathbf D_q^l=\rho_q^l\bigl(\phi_q^l(\mathbf X_q^l)\bigr).
 \label{eq:drbm_projection}
\end{equation}
The $1\times1$ projection $\phi_q^l$ produces $C_d=192$ channels.
The refinement $\rho_q^l$ applies a depthwise $3\times3$ and
a pointwise $1\times1$ convolution. Each block ends with
GroupNorm and GELU. Following CBAM~\cite{woo2018cbam}, each
stream computes a spatial mask from channelwise pooling,
\begin{equation}
 \mathbf M_q^l=\sigma\!\left(\operatorname{Conv}_{7\times7}
 [\operatorname{Avg}_c(\mathbf D_q^l),
  \operatorname{Max}_c(\mathbf D_q^l)]\right).
 \label{eq:region_attention}
\end{equation}
Here $\sigma$ denotes the sigmoid. We broadcast the mask across
channels and write $\widetilde{\mathbf D}_q^l=
\mathbf D_q^l\odot\mathbf M_q^l$ for the elementwise product.
Each gate uses a pointwise multilayer perceptron (MLP) $\psi_q^l$ with two $1\times1$
convolutions, an intermediate GELU, and hidden width $C_d/4$.

\subsubsection{Region modulation}
The attended features control a residual update,
\begin{equation}
\begin{aligned}
 \mathbf q_R^l&=\operatorname{clip}(\psi_R^l(\widetilde{\mathbf D}_R^l),-8,8),\\
 \mathbf G_R^l&=0.2+0.6\,\sigma(\mathbf q_R^l),\\
 \mathbf R^l&=\mathbf D_R^l+\alpha_R(\mathbf D_R^l\odot\mathbf G_R^l).
\end{aligned}
\label{eq:region_drbm}
\end{equation}
With $\alpha_R=0.5$, the multiplier lies in $[1.1,1.4]$,
preserving the sign of each activation.

\subsubsection{Boundary modulation}
We combine channelwise Sobel gradient magnitudes with a learned
depthwise separable $3\times3$ response $\mathcal C_{\rm edge}^l$,
\begin{equation}
\begin{aligned}
 \mathbf E_S^l&=\operatorname{Sobel}(\widetilde{\mathbf D}_B^l),\quad
 \mathbf E_L^l=\mathcal C_{\rm edge}^l(\widetilde{\mathbf D}_B^l),\\
 \eta^l&=\sigma\!\left(\operatorname{MLP}
  (\operatorname{GAP}(\widetilde{\mathbf D}_B^l))\right),\\
 \mathbf E^l&=\eta^l\mathbf E_S^l+(1-\eta^l)\mathbf E_L^l .
\end{aligned}
\label{eq:boundary_edge_fusion}
\end{equation}
Global average pooling (GAP) supplies the MLP with one feature
vector per sample and level, yielding a scalar $\eta^l$.
The fused response gates the original refined features,
\begin{equation}
\begin{aligned}
 \mathbf q_B^l&=\operatorname{clip}(\psi_B^l(\mathbf E^l),-8,8),\\
 \mathbf G_B^l&=0.5\,\sigma(\mathbf q_B^l),\qquad
 \mathbf B^l=\mathbf D_B^l\odot\mathbf G_B^l .
\end{aligned}
\label{eq:boundary_drbm}
\end{equation}
The Boundary gate retains at most half the magnitude of each
activation at the D-RBM output. Spatial attention guides both
gates, while the features they modulate bypass the attention
mask. The bounds apply before subsequent decoding or normalization.

\subsection{Encoder-Directed Structural Supervision}
\label{subsec:boundary_supervision}

\subsubsection{Boundary prediction}
We bilinearly upsample the two Boundary maps to $H\times W$,
average them, and apply a $1\times1$ head $\mathcal H_B$,
\begin{equation}
 \mathbf B_{\rm aux}=\tfrac12\sum_{l\in\mathcal S_B}
 \operatorname{Up}(\mathbf B^l),\quad
 \mathbf Z_B=\mathcal H_B(\mathbf B_{\rm aux}).
 \label{eq:boundary_aggregation}
\end{equation}
\subsubsection{Target and loss}
Dilation and erosion of the reference mask yield a band
spanning both sides of each transition,
\begin{equation}
 \mathbf Y_B=\operatorname{Dilate}(\mathbf Y,r)-
              \operatorname{Erode}(\mathbf Y,r).
 \label{eq:boundary_target}
\end{equation}
The training radius $r=2$ pixels is independent of the evaluation
tolerance. We combine binary cross-entropy (BCE) on logits
and Dice loss on probabilities with $\lambda_{BD}=1$,
\begin{equation}
 \mathcal L_B=\mathcal L_{\rm BCE}(\mathbf Z_B,\mathbf Y_B)
 +\lambda_{BD}\mathcal L_{\rm Dice}(\sigma(\mathbf Z_B),\mathbf Y_B).
 \label{eq:boundary_loss}
\end{equation}

\subsubsection{Gradient paths}
Let $\theta_E^k$ denote the parameters of the stem ($k=0$)
or encoder stage $k$ ($1\leq k\leq4$). For the Jacobian
$\mathbf J_{lk}=\partial\mathbf X_B^l/\partial\theta_E^k$
including both dates, the chain rule gives
\[
 \nabla_{\theta_E^k}\mathcal L_B=
 \sum_{\substack{l\in\mathcal S_B\\l\geq k}}
 \mathbf J_{lk}^{\mathsf T}\nabla_{\mathbf X_B^l}\mathcal L_B .
\]
The stem and stage one receive gradients through both levels,
stage two through level two alone. The sum is empty for stages
three and four. These stages receive updated features on
subsequent forward passes.

\subsubsection{Controls}
G0 sets $\lambda_B=0$. G1 trains the Boundary stream on
$\operatorname{StopGrad}(\mathbf X_B^l)$, preserving forward
values while blocking its loss gradient at the encoder.
Since the temporal operators have no trainable parameters,
detaching their inputs or outputs gives the same encoder
gradient isolation. G2 restores both gradient paths. G1 and G2 share the same
auxiliary target and Region inference graph. We exclude
auxiliary-only parameters from the clipping norm for the
deployed pathway to prevent indirect coupling through gradient
scaling (Sec.~\ref{subsec:component_ablation}).

\begin{figure*}[!t]
  \centering
%

\usetikzlibrary{arrows.meta}
 
\newcommand{\fsTitle}{\fontsize{8.5}{10}\selectfont\bfseries}
\newcommand{\fsBody}{\fontsize{7.5}{8.8}\selectfont}
\newcommand{\fsBlk}{\fontsize{7.5}{8.4}\selectfont}
 
\definecolor{fOrange}{HTML}{F0AE6A} \definecolor{fBeige}{HTML}{E4CF9C}
\definecolor{fLBlue}{HTML}{9DBDE8}  \definecolor{fTeal}{HTML}{7FB8B0}
\definecolor{fBlue}{HTML}{5B8FD6}   \definecolor{fGreen}{HTML}{7DBE6E}
\definecolor{pA}{HTML}{FDF6E8}      \definecolor{pB}{HTML}{F4F1FB}
\definecolor{pC}{HTML}{EEF5F4}
\definecolor{blkFill}{HTML}{D7E6F6} \definecolor{blkDraw}{HTML}{5F86B8}
\definecolor{trainingPath}{HTML}{AE444D}
 
\newcommand{\cube}[6]{%
  \filldraw[fill=#6!40!white, draw=#6!55!black, line width=0.25pt, line join=round]
    (#1,#2+#4) -- ++(#5,#5) -- ++(#3,0) -- ++(-#5,-#5) -- cycle;
  \filldraw[fill=#6!70!black, draw=#6!55!black, line width=0.25pt, line join=round]
    (#1+#3,#2) -- ++(#5,#5) -- ++(0,#4) -- ++(-#5,-#5) -- cycle;
  \filldraw[fill=#6, draw=#6!55!black, line width=0.25pt] (#1,#2) rectangle ++(#3,#4);}
\newcommand{\stack}[7]{%
  \foreach \cc [count=\ii from 0] in {#7}{\cube{#1+\ii*#3}{#2}{#4}{#5}{#6}{\cc}}}
\newcommand{\three}[3]{\stack{#1}{#2-2.25}{0.8}{0.8}{4.5}{1}{#3,#3,#3}}
\newcommand{\blob}{(0.20,0.30) -- (0.44,0.16) -- (0.72,0.24) -- (0.84,0.50)
                   -- (0.68,0.80) -- (0.40,0.84) -- (0.20,0.62) -- cycle}
 
\begin{adjustbox}{width=\linewidth}%
\begin{tikzpicture}[x=1mm, y=1mm, font=\fsBody,
  arr/.style   ={-{Stealth[length=3pt,width=2.6pt]}, line width=0.6pt},
  tarr/.style  ={-{Stealth[length=2.6pt,width=2.4pt]}, line width=0.5pt},
  train/.style ={draw=trainingPath, dash pattern=on 2.2pt off 1.3pt},
  trarr/.style ={tarr, train},
  panel/.style ={draw=black!65, line width=0.6pt, rounded corners=4pt},
  blk/.style   ={draw=blkDraw, fill=blkFill, line width=0.45pt,
                 rounded corners=1.2pt, align=center, font=\fsBlk,
                 minimum height=5mm, inner sep=0.5pt},
  br/.style    ={blk, minimum width=14.5mm},
  ds/.style    ={draw=trainingPath, text=trainingPath, fill=white,
                 line width=0.45pt, dash pattern=on 1.6pt off 1pt,
                 rounded corners=1pt, minimum width=8mm, minimum height=4.4mm,
                 inner sep=0pt},
  op/.style    ={circle, draw, line width=0.5pt, fill=white, inner sep=0pt,
                 minimum size=3.4mm},
]
\useasboundingbox (0,0) rectangle (182,54);
 
\def\yF{41} \def\yT{32.5} \def\yS{24} \def\yO{9}
 
\filldraw[panel, fill=pA] (1,0.4) rectangle (36,53.6);
\filldraw[panel, fill=pB] (38,0.4) rectangle (98,53.6);
\filldraw[panel, fill=pC] (100,0.4) rectangle (181,53.6);
 
\node[font=\fsTitle, anchor=west] at (2.6,51.2) {(a) Projection};
\node at (8.5,46.4) {$\mathbf{R}^l$};
\node at (29.2,46.4) {$P^l$};
\foreach \ll/\yy in {4/\yF, 3/\yT, 2/\yS, 1/\yO}{%
  \node at (3.9,\yy) {$\ll$};
  \three{6.8}{\yy}{fOrange}
  \draw[tarr] (10.6,\yy) -- (13.4,\yy);
  \node[blk, minimum width=11.5mm] at (19.25,\yy) {$1{\times}1$ conv};
  \draw[tarr] (25,\yy) -- (27.3,\yy);
  \three{27.5}{\yy}{fBeige}
}
\node at (3.9,46.4) {$l$};
\foreach \yy in {\yF, \yT, \yS}{\draw[line width=0.5pt] (31.1,\yy) -- (34,\yy);}
\draw[line width=0.5pt] (34,\yS) -- (34,\yF);
\draw[tarr] (34,\yT) -- (44.8,\yT);
\node at (40.3,\yT+1.9) {$P^l$};
 
\node[font=\fsTitle, anchor=west] at (39.6,51.2) {(b) Adaptive receptive field (ARF)};
 
\draw[line width=0.5pt] (45,25.5) -- (45,46.6);
\node[blk, minimum width=30mm, minimum height=4.4mm] (wts) at (62.5,46.6)
  {GAP $\to$ MLP $\to$ softmax};
\draw[tarr] (45,46.6) -- (wts.west);
\foreach \yy/\dd/\cl in {39.5/1/fBlue, 32.5/2/fGreen, 25.5/3/fOrange}{%
  \draw[tarr] (45,\yy) -- (47.4,\yy);
  \node[br, fill=\cl!25, draw=\cl!65!black] at (54.75,\yy) {$3{\times}3$, $d{=}\dd$};
  \draw[line width=0.5pt] (62,\yy) -- (67,\yy);
  \node at (64.5,\yy+1.9) {$U^l_{\dd}$};
}
\draw[line width=0.5pt] (67,25.5) -- (67,39.5);
\node[op, minimum size=4.2mm] (sum) at (72,\yT) {$\Sigma$};
\draw[tarr] (67,\yT) -- (sum.west);
\draw[tarr] (72,44.4) -- (sum.north);
\node[anchor=west] at (72.4,38.6) {$a^l$};
\draw[tarr] (sum.east) -- (79.8,\yT);
\three{80}{\yT}{fLBlue}
\node at (82.2,\yT+4.4) {$V^l$};
\node at (62,19.4) {$V^l=\sum_{j=1}^{3} a^l_j\,U^l_j,\quad l=2,3,4$};
 
\draw[tarr] (31.1,\yO) -- (54.8,\yO);
\node[blk, minimum width=14mm] at (62,\yO) {$3{\times}3$ conv};
\node[font=\fsBody\itshape] at (62,\yO+4.4) {level 1 (no ARF)};
\draw[tarr] (69,\yO) -- (79.8,\yO);
\three{80}{\yO}{fLBlue}
\node at (82.2,\yO+4.4) {$V^1$};
 
\draw[line width=0.5pt] (83.6,\yT) -- (88,\yT);
\draw[line width=0.5pt] (88,\yS) -- (88,\yF);
 
\node[font=\fsTitle, anchor=west] at (101.6,51.2)
  {(c) Weighted top-down fusion and prediction head};
\node[font=\fsBody\itshape, text=trainingPath] at (141,46.4) {training only};
 
\draw[tarr] (88,\yF) -- (112.8,\yF);
\node at (102,\yF+1.9) {$V^4$};
\foreach \ll/\yy in {3/\yT, 2/\yS}{%
  \draw[tarr] (88,\yy) -- (104.3,\yy);
  \node at (102,\yy+1.9) {$V^{\ll}$};
}
\draw[tarr] (83.6,\yO) -- (104.3,\yO);
\node at (102,\yO+1.9) {$V^1$};
 
\foreach \ll/\yy in {4/\yF, 3/\yT, 2/\yS, 1/\yO}{%
  \node[blk, minimum width=12mm] (sm\ll) at (119,\yy) {Smooth};
  \draw[tarr] (sm\ll.east) -- (127.3,\yy);
  \three{127.5}{\yy}{fTeal}
  \node at (134.8,\yy-2.3) {$T^{\ll}$};
}
\foreach \ll/\yy/\yp in {3/\yT/\yF, 2/\yS/\yT, 1/\yO/\yS}{%
  \node[op] (f\ll) at (106,\yy) {$+$};
  \draw[tarr] (f\ll.east) -- (sm\ll.west);
  \draw[tarr, rounded corners=1.5pt] (129.7,\yp-2.4) -- (129.7,\yy+3.7)
     -- (106,\yy+3.7) -- (f\ll.north);
}
 
\foreach \ll/\yy in {4/\yF, 3/\yT, 2/\yS}{%
  \draw[trarr] (131.9,\yy) -- (136.9,\yy);
  \node[ds] at (141,\yy) {$\mathit{DS}_{\ll}$};
}
\draw[trarr, rounded corners=1.5pt] (133.5,\yO) -- (133.5,14.3) -- (136.9,14.3);
\node[ds] at (141,14.3) {$\mathit{DS}_{1}$};
 
\draw[arr] (131.9,\yO) -- (147.3,\yO);
\node[blk, minimum width=15mm, minimum height=7mm] at (155,\yO) {prediction\\head};
\draw[arr] (162.5,\yO) -- (165.3,\yO);
\fill[black] (165.5,4.5) rectangle ++(9,9);
\begin{scope}[shift={(165.5,4.5)}, scale=9] \fill[white] \blob; \end{scope}
\draw[line width=0.35pt] (165.5,4.5) rectangle ++(9,9);
\node at (177.3,\yO) {$\hat{Y}$};
 
\node at (163.5,40.2)
  {$\tilde T^l=\dfrac{\tilde w_0V^l+\tilde w_1\,\mathrm{Up}(T^{l+1})}{\tilde w_0+\tilde w_1}$};
\node at (163.5,33) {$T^l=\mathrm{Smooth}(\tilde T^l)$};
\node at (163.5,28.8) {$\tilde w_k=\mathrm{ReLU}(w_k)+\epsilon$};
\node at (163.5,24.6) {Up: $\times2$ bilinear};
 
\end{tikzpicture}%
\end{adjustbox}
 
  \caption{Architecture of the proposed Weighted Adaptive Receptive Field Feature
  Pyramid Network (WARF-FPN). (a) Region features $R^l$ from the D-RBM Region
  stream are projected to $P^l$. (b) At $l=2,3,4$, the ARF block mixes three
  dilated $3\times3$ convolutions with input-conditioned weights $a^l$; at $l=1$
  a single $3\times3$ convolution is used. (c) Features are fused top-down with
  learnable positive normalized weights $\tilde{w}$ and smoothed to $T^l$; the
  prediction head maps $T^1$ to the change map. Deep-supervision heads
  $\mathrm{DS}_l$ are used only during training.}
  \label{fig:warf_fpn}
\end{figure*}
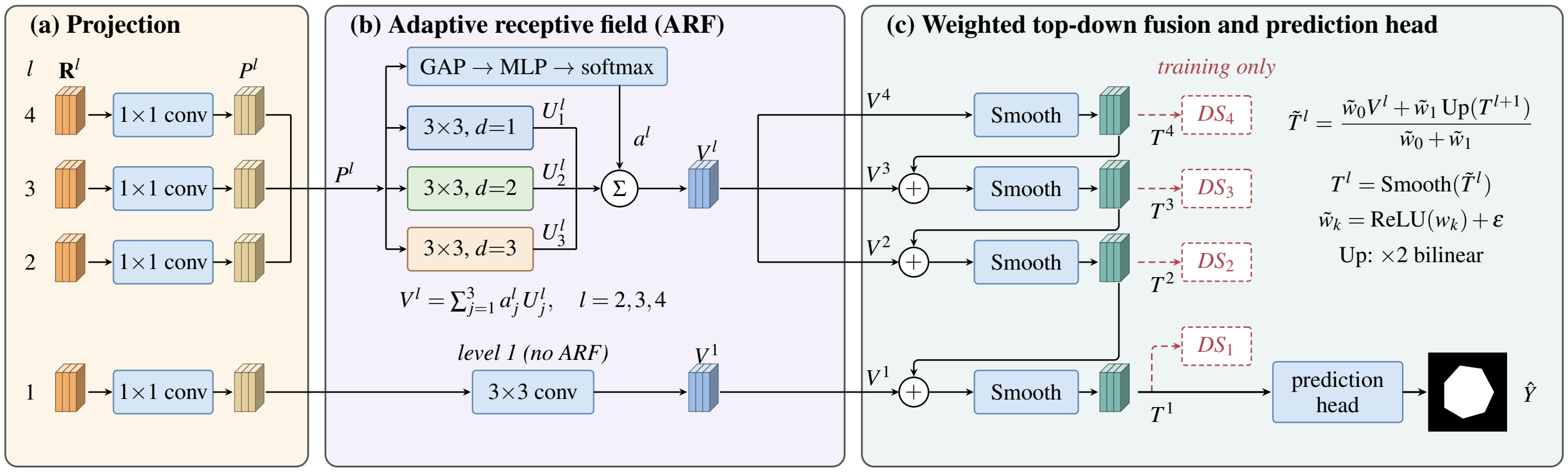

\subsection{Weighted Adaptive Receptive Field Feature Pyramid Network}
\label{subsec:warffpn}

\subsubsection{Adaptive receptive fields}
The Region decoder (WARF-FPN, Fig.~\ref{fig:warf_fpn}) extends
a feature pyramid~\cite{lin2017fpn} with input-dependent receptive
fields and learned cross-scale weights. A $1\times1$ convolution
projects $\mathbf R^l$ to $\mathbf P^l$. At level one, a
$3\times3$ convolution produces $\mathbf V^1$. At levels
$2$--$4$, three atrous branches~\cite{chen2017deeplabv3}
use dilation rates $d_j\in\{1,2,3\}$ and selective
weighting~\cite{li2019sknet},
\begin{equation}
\begin{aligned}
 \mathbf U_j^l&=\mathcal C_{3\times3}^{d_j}(\mathbf P^l),\quad
 \mathbf V^l=\sum_{j=1}^3 a_j^l\mathbf U_j^l,\\
 \mathbf a^l&=\operatorname{softmax}
  \bigl(\operatorname{MLP}(\operatorname{GAP}(\mathbf P^l))\bigr).
\end{aligned}
\label{eq:arf}
\end{equation}
Each projection and branch convolution is followed by BatchNorm
and GELU. The mixture weights vary by sample and level and are
shared across spatial positions. The three branches sample
nine positions over spans of three, five, and seven feature
cells per axis, respectively. The finest level retains dense
local sampling at stride four.

\subsubsection{Weighted top-down fusion}
Starting from $\mathbf T^4=\operatorname{Smooth}(\mathbf V^4)$,
weighted fusion~\cite{tan2020efficientdet} proceeds at $l=3,2,1$,
\begin{equation}
\begin{aligned}
 \widetilde{\mathbf T}^l
 &=\frac{\widetilde w_0^l\mathbf V^l+\widetilde w_1^l
 \operatorname{Up}_{\times2}(\mathbf T^{l+1})}
 {\widetilde w_0^l+\widetilde w_1^l},\\
 \mathbf T^l&=\operatorname{Smooth}(\widetilde{\mathbf T}^l),\qquad
 \widetilde w_k^l=\operatorname{ReLU}(w_k^l)+10^{-4}.
\end{aligned}
\label{eq:weighted_fpn_fusion}
\end{equation}
The upsampling is bilinear. Each merge has its own pair
of learned scalars, shared across image pairs. Normalizing the
positive weights makes each merge a convex combination before
smoothing with a $3\times3$ convolution, BatchNorm, and GELU. The prediction head reduces $\mathbf T^1$
to $C_d/2$ channels using a $3\times3$ convolution, BatchNorm,
and GELU. A $1\times1$ convolution followed by fourfold bilinear
upsampling yields $\mathbf Z$.

\subsection{Joint Optimization and Inference}
\label{subsec:training_objective}

\subsubsection{Region and side predictions}
The primary Region loss is
\begin{equation}
 \mathcal L_{\rm seg}=\mathcal L_{\rm BCE}(\mathbf Z,\mathbf Y)
 +\lambda_{\rm Dice}\mathcal L_{\rm Dice}(\sigma(\mathbf Z),\mathbf Y).
 \label{eq:segmentation_loss}
\end{equation}
A $1\times1$ side head at each $\mathbf T^l$ provides logits
$\mathbf Z_l$ bilinearly upsampled to the input resolution.
All four heads predict the full mask,
\begin{equation}
 \mathcal L_{DS}=\sum_{l=1}^4\gamma_l
 \bigl[\mathcal L_{\rm BCE}(\mathbf Z_l,\mathbf Y)
 +\lambda_D\mathcal L_{\rm Dice}(\sigma(\mathbf Z_l),\mathbf Y)\bigr].
 \label{eq:deep_supervision}
\end{equation}
We set $(\gamma_1,\gamma_2,\gamma_3,\gamma_4)=(0.1,0.2,0.3,0.4)$
and $\lambda_{\rm Dice}=\lambda_D=0.5$. The total loss is
\begin{equation}
 \mathcal L=\mathcal L_{\rm seg}+\lambda_B\mathcal L_B
 +\lambda_{DS}\mathcal L_{DS},
 \label{eq:total_loss}
\end{equation}
with $\lambda_B=0.05$ and $\lambda_{DS}=0.1$. For the shared encoder
parameters $\theta_E$, the gradient before clipping is
\[
\begin{aligned}
 \nabla_{\theta_E}\mathcal L
 &=\nabla_{\theta_E}\mathcal L_{\rm seg}
   +\lambda_{DS}\nabla_{\theta_E}\mathcal L_{DS}\\
 &\quad+\lambda_B\nabla_{\theta_E}\mathcal L_B .
\end{aligned}
\]
The first two terms reach the encoder through the Region decoder.
The final term follows the paths in
Sec.~\ref{subsec:boundary_supervision}. It has no direct gradient
with respect to the Region modulation or decoder parameters.

\subsubsection{Inference graph}
At inference we retain the encoder, Region modulation, and
primary decoder, with parameter sets $\theta_E$, $\theta_R$,
and $\theta_D$, respectively. Denoting the Boundary stream
and side-head parameters by $\theta_B$ and $\theta_{DS}$, we have
\[
\begin{aligned}
 \Theta_{\rm infer}&=\theta_E\cup\theta_R\cup\theta_D,\\
 \Theta_{\rm train}&=\Theta_{\rm infer}\cup\theta_B\cup\theta_{DS}.
\end{aligned}
\]
Removing the Boundary stream and four side heads reduces the
parameter count from 57.44 to 56.48 million.
For a fixed checkpoint in evaluation mode, these heads have
no forward path to $\mathbf Z$, so removal preserves the logits.
With the decision threshold $\tau_{\rm seg}$ selected on the
validation set, the final mask is
\[
 \hat{\mathbf Y}=\mathbf{1}\!\left[\sigma(\mathbf Z)
                  \geq\tau_{\rm seg}\right].
\]
\section{Experiments and Discussion}
\label{sec:experiments_discussion}

We evaluate how accurately the deployed Region stream recovers
changed pixels, delineates contours, and separates individual
change objects. The operator study examines which temporal
evidence each stream receives. The matched gradient study
tests whether allowing the Boundary loss to update the shared
encoder improves the final mask.

\subsection{Datasets and Evaluation Protocols}
\label{subsec:datasets}

We use $256\times256$ image pairs from two land-cover change
benchmarks and two building change benchmarks.

\subsubsection{DSIFN-CD}
DSIFN-CD~\cite{zhang2020dsifn} contains 3,600 training, 340
validation, and 48 test pairs at $512\times512$ pixels. The training
and validation images cover Beijing, Chengdu, Shenzhen, Chongqing,
and Wuhan. The test images cover Xi'an. This geographic separation
allows us to examine whether operator preferences on the validation
cities carry over to a held-out city. We resize each image by bilinear
interpolation and each mask by nearest-neighbor interpolation. Each
original pair contributes one evaluation sample, giving 48 test
samples at the network input resolution.

\begin{table}[t]
\centering
\caption{Training and implementation settings.}
\label{tab:implementation_settings}
\scriptsize
\setlength{\tabcolsep}{3.5pt}
\renewcommand{\arraystretch}{1.05}
\begin{tabular}{@{}ll@{}}
\toprule
\textbf{Setting} & \textbf{Value} \\
\midrule
Backbone & VMamba-Small, ImageNet pretrained \\
Input size & $256\times256$ \\
Iterations & 50,000 \\
Batch size & 8 \\
Optimizer & AdamW \\
Initial learning rate & $8\times10^{-5}$ \\
Weight decay & 0.03 \\
Scheduler & Cosine decay \\
Warmup & 1,500 iterations \\
Gradient clipping & 1.0 \\
Mixed precision & FP16 \\
Decoder dimension & 192 \\
Dilation rates & $\{1,2,3\}$ \\
Checkpoint selection & Maximum validation F1 \\
Threshold selection & Validation set \\
CPU & Intel Xeon w7-3565X, 32 cores, 64 threads \\
GPU & $3\times$ NVIDIA RTX 6000 Ada Generation, 48 GB \\
System memory & 512 GB RAM \\
Run configuration & One GPU per experiment \\
\bottomrule
\end{tabular}
\end{table}

\subsubsection{SYSU-CD}
We use the 12,000 training, 4,000 validation, and 4,000 test pairs
of SYSU-CD~\cite{shi2022dsamnet} at their native $256\times256$
resolution. We also use SYSU-CD as a target for transfer from
DSIFN-CD.

\subsubsection{WHU-CD}
WHU-CD~\cite{ji2019whu} provides aerial imagery of Christchurch,
New Zealand. The adopted partition comprises 6,096 training,
762 validation, and 762 test pairs of nonoverlapping
$256\times256$ tiles.

\subsubsection{LEVIR-CD+}
Of the 985 source pairs in LEVIR-CD+~\cite{chen2020stanet,shen2021s2looking}, we
split the 637 training pairs in an 80:20 ratio before extracting
patches. This assigns all patches from a source pair to the same
subset. The remaining 348 evaluation pairs yield 5,568 nonoverlapping
$256\times256$ tiles. We use this evaluation set for both the
within-dataset comparison and transfer from DSIFN-CD.

\subsection{Implementation Details}
\label{subsec:implementation_details}

\subsubsection{Training and model selection}
We train ORBIT-Mamba in PyTorch on one GPU per run for
50,000 iterations with a batch size of eight. We use AdamW,
1,500 warmup iterations, and cosine decay.
Table~\ref{tab:implementation_settings} lists the optimization
settings. We use the loss weights in
Sec.~\ref{subsec:training_objective} unless varied in an ablation.

For each seed, we retain the checkpoint with the highest validation
F1 and fix the validation-selected decision threshold
$\tau_{\rm seg}$ before evaluation. The operator comparison uses
DSIFN-CD validation F1 to select the pair in
\eqref{eq:final_operators}. For source-only transfer, we retain
both the DSIFN-CD weights and the source threshold on each target.

\subsubsection{Comparison protocol}
We use the same data partitions, threshold selection procedure,
and implementations of F1 and BF1 for all methods. MambaRefine-CD retains its original MambaVision
backbone. We report means over three independent training seeds
for the main benchmark, the DSIFN-CD operator grid, and the
loss-weight sweep. We pair runs by seed in the gradient study.
For the structural and object analyses, each comparison refers
to the methods listed for that dataset in the corresponding table.

\begin{table*}[!t]
\centering

\caption{Comparison of computational efficiency and binary change detection performance on SYSU-CD, LEVIR-CD+, and DSIFN-CD. Efficiency is measured on one RTX 6000 Ada GPU (batch 1, $256\times256$ pairs, FP32, eager mode). Type: C, CNN; T, Transformer; E, edge-aware; M, Mamba; F, foundation model. The best, second-best, and third-best results are highlighted in \first{red}, \second{blue}, and \third{green}, respectively.}

\label{tab:acc_three}

\scriptsize
\setlength{\tabcolsep}{1.8pt}
\renewcommand{\arraystretch}{1.10}

\begin{adjustbox}{max width=\textwidth}
\begin{tabular}{
@{}cl
@{\hspace{4pt}}rrr
@{\hspace{5pt}}rrrrr
@{\hspace{5pt}}rrrrr
@{\hspace{5pt}}rrrrr@{}
}

\toprule

& & \multicolumn{3}{c}{Efficiency}
  & \multicolumn{5}{c}{SYSU-CD}
  & \multicolumn{5}{c}{LEVIR-CD+}
  & \multicolumn{5}{c}{DSIFN-CD} \\

\cmidrule(lr){3-5}
\cmidrule(lr){6-10}
\cmidrule(lr){11-15}
\cmidrule(l){16-20}

Type & Method
& Params & Mem. & FPS
& Rec. & Pre. & OA & F1 & BF1
& Rec. & Pre. & OA & F1 & BF1
& Rec. & Pre. & OA & F1 & BF1 \\

& & (M) & (MiB) & 
& \multicolumn{5}{c}{(\%)}
& \multicolumn{5}{c}{(\%)}
& \multicolumn{5}{c}{(\%)} \\

\midrule


\multirow{10}{*}{C}

& SChanger \cite{zhou2025schanger}
& \third{2.37} & 209.9 & 46.4
& 81.55 & 77.20 & 89.97 & 79.32 & 14.05
& 81.12 & 79.06 & 98.36 & 80.07 & 73.64
& 66.12 & 66.47 & 88.57 & 66.29 & 28.47 \\

& CGNet \cite{han2023cgnet}
& 38.98 & 524.9 &  76.58
& 75.12 & 84.19 & 90.81 & 79.40 & 24.87
& 77.46 & \third{85.72} & 98.56 & 81.38 & \third{76.51}
& \first{79.70} & 50.79 & 83.43 & 62.04 & \third{29.03} \\

& FC-Siam-Conc \cite{daudt2018fully}
& \second{1.55} & \third{70.9} & 93.5
& 76.09 & 79.55 & 89.75 & 77.78 & 19.39
& 76.23 & 76.78 & 98.09 & 76.50 & 71.75
& 75.83 & 42.88 & 78.73 & 54.79 & 18.11 \\

& FC-EF \cite{daudt2018fully}
& \first{1.35} & \first{56.3} & 101.4
& 75.96 & 78.28 & 89.36 & 77.10 & 18.57
& 77.85 & 69.05 & 97.68 & 73.19 & 64.97
& 63.65 & 58.16 & 86.04 & 60.78 & 19.55 \\

& Siam-NestedUNet \cite{fang2022snunet}
& 12.03 & 231.9 & 63.3
& 79.97 & 78.39 & 90.08 & 79.17 & 15.41
& 81.29 & 79.65 & 98.39 & 80.46 & 73.86
& 74.82 & 47.88 & 81.88 & 58.39 & 23.74 \\

& FC-Siam-Diff \cite{daudt2018fully}
& \first{1.35} & \second{67.2} & 84.4
& 71.29 & 82.08 & 89.56 & 76.30 & 18.53
& \third{86.50} & 61.60 & 97.25 & 71.96 & 54.47
& 57.84 & 58.75 & 85.93 & 58.29 & 16.91 \\

& STANet \cite{chen2020stanet}
& 16.93 & 596.2 & \second{126.7}
& 78.41 & 76.19 & 89.13 & 77.28 & 19.62
& 78.65 & 72.49 & 97.91 & 75.44 & 63.88
& 41.84 & \first{79.53} & 88.29 & 54.83 & 16.13 \\

& DSAMNet \cite{shi2022dsamnet}
& 16.95 & 163.2 & \first{158.1}
& \third{84.16} & 69.26 & 87.45 & 75.99 & 11.96
& 78.97 & 70.40 & 97.79 & 74.44 & 53.70
& 70.27 & 44.74 & 80.20 & 54.67 & 23.74 \\

& HANet \cite{hanet}
& 3.03 & 422.7 & 42.0
& 78.14 & 73.64 & 88.25 & 75.83 & 11.36
& 80.64 & 76.30 & 98.19 & 78.41 & 70.43
& 61.09 & 47.54 & 81.93 & 53.47 & 24.18 \\

& IFNet \cite{zhang2020dsifn}
& 50.71 & 358.0 & \third{108.3}
& 67.72 & 75.62 & 87.24 & 71.45 & 11.58
& 75.10 & 73.13 & 97.86 & 74.10 & 34.89
& 61.53 & 36.47 & 75.24 & 45.79 & 13.25 \\

\midrule


\multirow{3}{*}{T}

& BIT \cite{chen2022bit}
& 12.40 &  493.0 & 70.15
& 75.84 & 76.52 & 88.81 & 76.18 & 17.80
& 79.46 & 80.47 & 98.38 & 79.96 & 71.43
& 65.52 & 69.23 & \third{89.19} & 67.32 & 28.19 \\

& ChangeFormer \cite{bandara2022changeformer}
& 29.75 & 199.7 & 50.3
& 78.63 & 74.20 & 88.51 & 76.35 & 15.91
& 75.05 & 74.72 & 97.95 & 74.88 & 65.25
& 73.97 & 49.96 & 82.99 & 59.64 & 24.22 \\

& BiFA \cite{zhang2024bifa}
& 9.87 & 747.5 & 24.9
& 72.02 & 80.59 & 89.31 & 76.06 & 14.87
& 77.85 & 77.60 & 98.18 & 77.72 & 65.81
& 71.42 & 49.91 & 82.96 & 58.76 & 26.92 \\

\midrule


\multirow{4}{*}{E}

& EGAFNet \cite{wang2026egafnet}
& 8.73 & 164.4 & 66.3
& 82.44 & 84.32 & 92.24 & 83.37 & 21.64
& 81.52 & 79.26 & 98.38 & 80.38 & 67.46
& \second{77.47} & 58.77 & 86.93 & 66.84 & 21.94 \\

& EGENet \cite{jing2024egenet}
& 20.70 & 189.9 & 61.7
& 77.16 & 74.54 & 88.40 & 75.83 & 11.40
& 78.63 & 80.84 & 98.37 & 79.72 & 63.85
& 64.27 & 52.92 & 84.21 & 58.04 & 17.26 \\

& EdgeRefNet \cite{hussin2026edgerefnet}
& 46.29 & 287.5 & 57.6
& 78.55 & 74.81 & 88.70 & 76.63 & 12.33
& 80.73 & 83.51 & 98.57 & 82.10 & 68.69
& 54.11 & 58.50 & 85.68 & 56.22 & 16.06 \\

& EGPNet \cite{zhu2023egpnet}
& 44.67 & 377.1 & 72.7
& \first{84.91} & 77.52 & 90.64 & 81.05 & 18.74
& 79.84 & 80.00 & 98.37 & 79.92 & 69.19
& 71.20 & 54.51 & 85.01 & 61.75 & 19.78 \\

\midrule


\multirow{5}{*}{M}

& ChangeMamba \cite{chen2024changemamba}
& 54.00 & 385.5 & 25.5
& 76.77 & \first{88.36} & 92.14 & 82.16 & \third{31.97}
& \second{86.90} & \second{86.29} & \second{98.90}
& \second{86.59} & 73.76
& 61.13 & 67.92 & 88.49 & 64.35 & 19.03 \\

& CDMamba \cite{zhang2025cdmamba}
& 11.91 & 172.4 & 45.2
& 77.75 & 73.89 & 88.27 & 75.77 & 12.73
& 72.35 & 75.20 & 97.90 & 73.74 & 56.78
& 43.52 & 33.48 & 75.70 & 37.85 & 14.32 \\

& CD-Lamba \cite{wu2026cdlamba}
&  28.74 & 263.2 & 7.44
& 80.84 & 83.00 & 91.58 & 81.91 & 19.81
& 83.55 & 83.10 & 98.64 & 83.32 & 71.29
& \third{76.19} & 56.70 & 86.07 & 65.02 & 22.79 \\

& RSM-CD \cite{zhao2024rsmamba}
& 51.95 & 327.9 & 46.7
& 78.32 & 77.99 & 89.68 & 78.16 & 16.45
& 82.55 & 81.23 & 98.51 & 81.88 & 70.15
& 64.13 & 56.56 & 85.53 & 60.11 & 24.73 \\

& MambaRefine-CD \cite{11691356}
& 59.26 & 411.9 & 34.27
& 82.40 & 84.41 & 92.26 & 83.39 & \second{41.14}
& 86.48 & 83.94 & 98.78 & 85.19 & \second{82.28}
& 75.63 & 60.22 & 87.37 & 67.05 & \second{35.46} \\

\midrule


\multirow{2}{*}{F}

& SAM-Mamba (B+) \cite{li2025sammamba}
& 89.02 & 521.8 & 34.4
& 83.07 & \third{85.23} & \third{92.61}
& \third{84.14} & 23.38
& 86.06 & 84.73 & \third{98.80} & \third{85.39} & 74.69
& 74.19 & 63.89 & 88.49 & \third{68.65} & 27.85 \\

& PeftCD-SAM2-LoRA \cite{dong2026peftcd}
& 222.30 & 984.1 & 13.79
& \second{84.17} & \second{86.09} & \first{93.06}
& \first{85.12} & 26.26
& 86.06 & 83.08 & 98.72 & 84.55 & 75.43
& 60.71 & \second{79.25} & \first{90.62}
& \second{68.75} & 23.20 \\

\midrule


\textbf{Ours} & \textbf{ORBIT-Mamba}

& 57.44 & 291.0 & 31.1

& 83.71 & 84.99 & \second{92.67}
& \second{84.35} & \first{44.73}

& \first{88.50} & \first{86.79} & \first{98.98}
& \first{87.64} & \first{83.63}

& 69.58 & \third{71.56} & \second{90.14}
& \first{70.56} & \first{37.15} \\

\bottomrule

\end{tabular}
\end{adjustbox}
\end{table*}

\subsection{Evaluation Metrics}
\label{subsec:metrics}

\subsubsection{Region accuracy}
We treat change as the positive class. Given the pixel counts of
true positives (TP), false positives (FP), true negatives (TN),
and false negatives (FN), we compute precision, recall, F1, and
overall accuracy (OA) as
\begin{equation}
\begin{aligned}
\mathrm{Pre.}&=\frac{\mathrm{TP}}{\mathrm{TP}+\mathrm{FP}},&
\mathrm{Rec.}&=\frac{\mathrm{TP}}{\mathrm{TP}+\mathrm{FN}},\\
\mathrm{F1}&=\frac{2\,\mathrm{Pre.}\,\mathrm{Rec.}}
{\mathrm{Pre.}+\mathrm{Rec.}},&
\mathrm{OA}&=\frac{\mathrm{TP}+\mathrm{TN}}
{\mathrm{TP}+\mathrm{TN}+\mathrm{FP}+\mathrm{FN}}.
\end{aligned}
\end{equation}
F1 measures agreement on changed pixels. OA also credits correctly
classified background pixels.

\subsubsection{Boundary localization}
We extract boundary bands from the thresholded Region prediction
and the reference mask using the morphological difference in
\eqref{eq:boundary_target} with radius $r=2$ pixels. Denote these
bands for image $i$ by $\mathcal{B}_i^p$ and $\mathcal{B}_i^g$.
Following the principle of boundary precision and
recall~\cite{csurka2013good}, we count a band pixel as matched
if the other band contains a pixel within a square neighborhood
of radius $\tau$. For two nonempty bands, with
$\mathcal{D}_{\tau}$ denoting square dilation, we obtain
\begin{equation}
\begin{aligned}
P_{B,i}&=\frac{|\mathcal{B}_{i}^{p}\cap
\mathcal{D}_{\tau}(\mathcal{B}_{i}^{g})|}{|\mathcal{B}_{i}^{p}|},\\
R_{B,i}&=\frac{|\mathcal{B}_{i}^{g}\cap
\mathcal{D}_{\tau}(\mathcal{B}_{i}^{p})|}{|\mathcal{B}_{i}^{g}|}.
\end{aligned}
\end{equation}
The image score $b_i$ is the harmonic mean of $P_{B,i}$ and
$R_{B,i}$. We assign $b_i=1$ when both bands are empty and
$b_i=0$ when exactly one band is empty or no pixels match.
For $N$ images and the subset $\mathcal{C}$ with at least one
reference change pixel, the two averages are
\begin{equation}
\mathrm{BF1}_{\mathrm{All}}=\frac{1}{N}\sum_{i=1}^{N}b_i,
\qquad
\mathrm{BF1}_{\mathrm{C}}=\frac{1}{|\mathcal{C}|}
\sum_{i\in\mathcal{C}}b_i,
\label{eq:bf1_aggregation}
\end{equation}
The benchmark reports $\mathrm{BF1}_{\mathrm{All}}$ as BF1 at
$\tau=2$. We report $\mathrm{BF1}_{\mathrm{C}}$ as BF1-C.
Both averages give equal weight to each included image. If
$p=|\mathcal{C}|/N$ and $b_0$ is the mean on the remaining images
when present, then
\[
\mathrm{BF1}_{\mathrm{All}}=
p\,\mathrm{BF1}_{\mathrm{C}}+(1-p)b_0 .
\]
This decomposition makes the contribution of unchanged tiles
explicit. BF1-C retains missed changes on positive tiles even
when the prediction is empty.

The structural comparison reports $\tau\in\{1,2,6\}$ pixels with
$r$ held fixed. Thus, a one-pixel tolerance measures proximity
between the extracted bands. We also compute Boundary IoU
(BIoU)~\cite{cheng2021boundary} as the intersection over union
of inner bands formed by two iterations of erosion with a
cross-shaped structuring element. For average symmetric surface
distance (ASSD), we pool nearest-contour Euclidean distances in
both directions within each tile, then average the tile means
over tiles with two nonempty surfaces. ASSD measures displacement
where both contours exist. BF1-C also accounts for complete
omissions. All distances refer to the evaluation grid.
Section~\ref{subsec:geospatial_analysis} defines the object and
area measures.

\begin{table}[!t]
\centering

\caption{Comparison of binary change detection methods on
WHU-CD. All accuracy metrics are reported in percentages.
Type: C, CNN; T, Transformer; E, edge-aware; M, Mamba; F,
foundation model. The best, second-best, and third-best results are highlighted
in \first{red}, \second{blue}, and \third{green},
respectively.}

\label{tab:whu_acc}

\scriptsize
\setlength{\tabcolsep}{2.0pt}
\renewcommand{\arraystretch}{1.10}

\begin{adjustbox}{max width=\columnwidth}
\begin{tabular}{@{}cl@{\hspace{4pt}}rrrrr@{}}

\toprule

Type & Method & Rec. & Pre. & OA & F1 & BF1 \\

\midrule


\multirow{10}{*}{C}

& SChanger \cite{zhou2025schanger}
& 86.11 & 88.71 & 98.80 & 87.39 & 58.39 \\

& CGNet \cite{han2023cgnet}
& 92.99 & 93.64 & 99.36 & 93.31 & 81.38 \\

& FC-Siam-Conc \cite{daudt2018fully}
& 89.07 & 69.20 & 97.56 & 77.89 & 47.33 \\

& FC-EF \cite{daudt2018fully}
& 80.67 & 87.29 & 98.50 & 83.85 & 58.18 \\

& Siam-NestedUNet \cite{fang2022snunet}
& 83.74 & 83.34 & 98.41 & 83.54 & 50.79 \\

& FC-Siam-Diff \cite{daudt2018fully}
& \first{95.40} & 56.99 & 96.31 & 71.35 & 21.48 \\

& STANet \cite{chen2020stanet}
& 86.77 & 87.45 & 98.76 & 87.11 & 51.51 \\

& DSAMNet \cite{shi2022dsamnet}
& 91.67 & 86.57 & 98.91 & 89.05 & 58.55 \\

& HANet \cite{hanet}
& 84.12 & 88.60 & 98.71 & 86.30 & 53.61 \\

& IFNet \cite{zhang2020dsifn}
& 81.47 & 86.44 & 98.49 & 83.89 & 32.45 \\

\midrule


\multirow{3}{*}{T}

& BIT \cite{chen2022bit}
& 88.45 & 90.37 & 98.99 & 89.40 & 68.79 \\

& ChangeFormer \cite{bandara2022changeformer}
& 73.86 & 84.88 & 98.11 & 78.99 & 34.46 \\

& BiFA \cite{zhang2024bifa}
& 83.86 & 91.63 & 98.85 & 87.57 & 59.32 \\

\midrule


\multirow{4}{*}{E}

& EGAFNet \cite{wang2026egafnet}
& 91.35 & 88.20 & 98.99 & 89.75 & 67.33 \\

& EGENet \cite{jing2024egenet}
& 71.33 & 80.55 & 97.79 & 75.66 & 23.37 \\

& EdgeRefNet \cite{hussin2026edgerefnet}
& 80.55 & 81.38 & 98.17 & 80.96 & 41.18 \\

& EGPNet \cite{zhu2023egpnet}
& 86.11 & 85.95 & 98.65 & 86.03 & 61.52 \\

\midrule


\multirow{5}{*}{M}

& ChangeMamba \cite{chen2024changemamba}
& 94.01 & \second{96.44} & \third{99.54}
& \third{95.21} & \third{86.05} \\

& CDMamba \cite{zhang2025cdmamba}
& 92.01 & 95.58 & 99.51 & 93.76 & 57.38 \\

& CD-Lamba \cite{wu2026cdlamba}
& 88.96 & 93.94 & 99.19 & 91.38 & 67.28 \\

& RSM-CD \cite{zhao2024rsmamba}
& 86.21 & 89.44 & 98.84 & 87.79 & 58.67 \\

& MambaRefine-CD \cite{11691356}
& \third{95.15} & 95.57 & \second{99.55}
& \second{95.36} & \second{91.94} \\

\midrule


\multirow{2}{*}{F}

& SAM-Mamba (B+) \cite{li2025sammamba}
& 89.13 & 91.54 & 99.08 & 90.32 & 62.49 \\

& PeftCD-SAM2-LoRA \cite{dong2026peftcd}
& 93.49 & \third{95.71} & 99.48 & 94.59 & 80.10 \\

\midrule


\textbf{Ours} & \textbf{ORBIT-Mamba}
& \second{95.31}
& \first{96.83}
& \first{99.62}
& \first{96.06}
& \first{92.86} \\

\bottomrule

\end{tabular}
\end{adjustbox}

\end{table}
\begin{table}[t]
\centering
\caption{Object-level correspondence and changed-area accuracy. The best, second-best, and third-best values within each dataset are highlighted in \textcolor[HTML]{BE0000}{\textbf{red}}, \textcolor[HTML]{004BB4}{blue}, and \textcolor[HTML]{007D32}{green}, respectively.}
\label{tab:geospatial_results}
\footnotesize
\setlength{\tabcolsep}{2pt}
\renewcommand{\arraystretch}{1.10}
\begin{tabular*}{\columnwidth}{@{\extracolsep{\fill}}lrrrr@{}}
\toprule
& \multicolumn{2}{c}{Object accuracy} & \multicolumn{1}{c}{Area} & \multicolumn{1}{c}{Omission} \\
\cmidrule(lr){2-3}\cmidrule(lr){4-4}\cmidrule(l){5-5}
Model & \multicolumn{1}{c}{F1 $\uparrow$} & \multicolumn{1}{c}{IoU $\uparrow$} & \multicolumn{1}{c}{MAE $\downarrow$} & \multicolumn{1}{c}{Miss $\downarrow$} \\
& \multicolumn{1}{c}{(\%)} & \multicolumn{1}{c}{(\%)} & \multicolumn{1}{c}{(px$^2$)} & \multicolumn{1}{c}{(\%)} \\
\midrule
\multicolumn{5}{@{}l}{\textit{WHU-CD}} \\
EGAFNet & 57.21 & 87.41 & 474.16 & \textcolor[HTML]{007D32}{26.06} \\
SAM-Mamba & 60.08 & 87.65 & 468.10 & 30.12 \\
ChangeMamba & \textcolor[HTML]{007D32}{72.94} & \textcolor[HTML]{007D32}{89.27} & \textcolor[HTML]{004BB4}{312.78} & \textcolor[HTML]{004BB4}{21.43} \\
PeftCD-SAM2-LoRA & \textcolor[HTML]{004BB4}{78.88} & \textcolor[HTML]{004BB4}{90.43} & \textcolor[HTML]{007D32}{327.22} & \textcolor[HTML]{004BB4}{21.43} \\
\cmidrule(l){1-5}
\textbf{ORBIT-Mamba} & \textcolor[HTML]{BE0000}{\textbf{85.14}} & \textcolor[HTML]{BE0000}{\textbf{91.31}} & \textcolor[HTML]{BE0000}{\textbf{184.80}} & \textcolor[HTML]{BE0000}{\textbf{14.86}} \\
\midrule
\multicolumn{5}{@{}l}{\textit{LEVIR-CD+}} \\
SAM-Mamba & \textcolor[HTML]{007D32}{70.97} & \textcolor[HTML]{007D32}{83.42} & \textcolor[HTML]{004BB4}{500.57} & \textcolor[HTML]{007D32}{26.97} \\
PeftCD-SAM2-LoRA & \textcolor[HTML]{004BB4}{73.43} & \textcolor[HTML]{004BB4}{84.24} & \textcolor[HTML]{007D32}{569.97} & \textcolor[HTML]{BE0000}{\textbf{19.73}} \\
\cmidrule(l){1-5}
\textbf{ORBIT-Mamba} & \textcolor[HTML]{BE0000}{\textbf{75.69}} & \textcolor[HTML]{BE0000}{\textbf{84.66}} & \textcolor[HTML]{BE0000}{\textbf{405.07}} & \textcolor[HTML]{004BB4}{22.09} \\
\bottomrule
\end{tabular*}
\par\vspace{2pt}
\end{table}

\subsection{Comparison With Existing Methods}
\label{subsec:sota}

Tables~\ref{tab:acc_three} and~\ref{tab:whu_acc} compare
ORBIT-Mamba with 24 detectors spanning convolutional,
Transformer, edge-aware, state-space, and foundation-model
approaches. ORBIT-Mamba achieves the highest BF1 on all four
benchmarks and the highest changed-class F1 on DSIFN-CD,
LEVIR-CD+, and WHU-CD.

\subsubsection{Land-cover change}
On the geographically held-out DSIFN-CD test set, ORBIT-Mamba
achieves 70.56\% F1 and 37.15\% BF1. The respective margins over
the strongest competitors are 1.81 percentage points in F1 over
PeftCD-SAM2-LoRA and 1.69 points in BF1 over MambaRefine-CD.
On SYSU-CD, the two metrics rank the methods differently.
PeftCD-SAM2-LoRA achieves the highest F1 at 85.12\%, followed
by ORBIT-Mamba at 84.35\%. ORBIT-Mamba achieves 44.73\% BF1,
3.59 points above the next highest value of 41.14\% from
MambaRefine-CD. The SYSU-CD comparison illustrates why we
evaluate localization separately from region overlap.

\subsubsection{Building change}
On LEVIR-CD+, the proposed detector achieves 87.64\% F1 and 83.63\% BF1,
exceeding ChangeMamba in F1 by 1.05 points and MambaRefine-CD
in BF1 by 1.35 points. On WHU-CD, F1 reaches 96.06\% and BF1
reaches 92.86\%, gains of 0.70 and 0.92 points over MambaRefine-CD.
The WHU-CD improvement combines a precision increase from 95.57\%
to 96.83\% with a recall increase from 95.15\% to 95.31\%.

\subsection{Structural Localization Analysis}
\label{subsec:structural_analysis}

\begin{table*}[!t]
\centering

\caption{Comparison of structural localization performance on
LEVIR-CD+ and WHU-CD. F1 and BF1 correspond to the main
benchmark results. BF1-C denotes Boundary F1 evaluated on
images containing reference changes at matching tolerances
of 1, 2, and 6 pixels. BIoU denotes Boundary IoU and ASSD
denotes average symmetric surface distance. The best,
second-best, and third-best results within each dataset
are highlighted in \first{red}, \second{blue}, and
\third{green}, respectively.}

\label{tab:structural_localization}

\footnotesize
\setlength{\tabcolsep}{4pt}
\renewcommand{\arraystretch}{1.15}

\begin{adjustbox}{max width=\textwidth}
\begin{tabular*}{\textwidth}{
@{\extracolsep{\fill}}cl
@{\hspace{6pt}}rr
@{\hspace{6pt}}rrr
@{\hspace{6pt}}rr@{}
}

\toprule

& & \multicolumn{2}{c}{Benchmark Accuracy}
  & \multicolumn{3}{c}{Boundary Localization (BF1-C)}
  & \multicolumn{2}{c}{Structural Agreement} \\

\cmidrule(lr){3-4}
\cmidrule(lr){5-7}
\cmidrule(l){8-9}

Dataset & Method
& F1 $\uparrow$
& BF1 $\uparrow$
& @1 $\uparrow$
& @2 $\uparrow$
& @6 $\uparrow$
& BIoU $\uparrow$
& ASSD $\downarrow$ \\

& 
& \multicolumn{2}{c}{(\%)}
& \multicolumn{3}{c}{(\%)}
& (\%) & (px) \\

\midrule


\multirow{3}{*}{LEVIR-CD+}

& SAM-Mamba (B+) \cite{li2025sammamba}
& \second{85.39} & \third{74.69}
& \third{67.77} & \third{72.58} & \third{77.86}
& \third{22.23} & \third{11.89} \\

& PeftCD-SAM2-LoRA \cite{dong2026peftcd}
& \third{84.55} & \second{75.43}
& \second{70.95} & \first{75.62} & \first{80.33}
& \second{23.76} & \second{11.46} \\

\cmidrule(l){2-9}

& \textbf{ORBIT-Mamba}
& \first{87.64} & \first{83.63}
& \first{71.09} & \second{75.51} & \second{79.89}
& \first{25.66} & \first{10.66} \\

\midrule


\multirow{4}{*}{WHU-CD}

& EGAFNet \cite{wang2026egafnet}
& 89.75 & \third{67.33}
& \third{57.62} & \third{61.63} & \third{68.20}
& \third{26.00} & \third{11.36} \\

& SAM-Mamba (B+) \cite{li2025sammamba}
& \third{90.32} & 62.49
& 52.20 & 57.47 & 64.86
& 22.84 & 11.86 \\

& PeftCD-SAM2-LoRA \cite{dong2026peftcd}
& \second{94.59} & \second{80.10}
& \second{65.93} & \second{70.54} & \second{76.14}
& \second{30.40} & \second{6.67} \\

\cmidrule(l){2-9}

& \textbf{ORBIT-Mamba}
& \first{96.06} & \first{92.86}
& \first{74.61} & \first{78.52} & \first{83.69}
& \first{40.17} & \first{4.81} \\

\bottomrule

\end{tabular*}
\end{adjustbox}

\end{table*}

Table~\ref{tab:structural_localization} examines how closely
predicted boundaries follow building changes on tiles that contain
them. We compare methods within each dataset because a fixed
pixel tolerance can cover different ground distances across
datasets.

\subsubsection{WHU-CD}
ORBIT-Mamba achieves BF1-C scores of 74.61\%, 78.52\%, and
83.69\% at tolerances of one, two, and six pixels, respectively.
The corresponding margins over PeftCD-SAM2-LoRA, the strongest
alternative in this comparison, are 8.68, 7.98, and 7.55
percentage points. The largest margin occurs at the strictest
tolerance. The same comparison gives a BIoU increase from
30.40\% to 40.17\% and an ASSD decrease from 6.67 to 4.81
pixels.

\subsubsection{LEVIR-CD+}
At one pixel, ORBIT-Mamba achieves 71.09\% BF1-C and
PeftCD-SAM2-LoRA achieves 70.95\%. At two and six pixels, the
respective scores are 75.51\% and 79.89\% for ORBIT-Mamba and
75.62\% and 80.33\% for PeftCD-SAM2-LoRA. The differences are
within 0.44 points at all three tolerances. BIoU and ASSD
separate these methods more clearly. ORBIT-Mamba increases
BIoU from 23.76\% to 25.66\% and reduces ASSD from 11.46 to
10.66 pixels. These results locate the clearest gains on
LEVIR-CD+ in inner-band overlap and mean contour distance.

\subsection{Geospatial Accuracy Analysis}
\label{subsec:geospatial_analysis}

\subsubsection{Change objects and area}
A narrow bridge of predicted change can merge two nearby
buildings while adding few pixels to the predicted area. We
therefore measure object correspondence and area error separately.
We extract eight-connected components from each predicted and
reference mask. Within a tile, we process candidate pairs in
descending IoU order, accepting a pair if its IoU is at least
0.5 and both components remain unmatched. Each accepted pair
counts as one true positive. Unmatched predictions and references
count as false positives and false negatives, respectively.
Object F1 uses these counts, and matched-object IoU measures
overlap among accepted pairs. Objects are defined within tiles,
so a component represents a connected region of annotated change.

Let $\hat{Y}_i$ and $Y_i$ be the predicted and reference sets of
changed pixels. We measure mean absolute error in changed area
per tile as
\begin{equation}
E_A=\frac{1}{N}\sum_{i=1}^{N}
\bigl||\hat{Y}_i|-|Y_i|\bigr|,
\end{equation}
where each pixel contributes one unit of area on the evaluation
grid. Taking the absolute difference before averaging prevents
overestimation on one tile from offsetting underestimation on
another. Within a tile, omissions and additions can offset each
other, which motivates reporting object F1 alongside $E_A$.

\subsubsection{Building change inventories}
Table~\ref{tab:geospatial_results} reports 85.14\% object F1
and 91.31\% matched-object IoU for ORBIT-Mamba on WHU-CD.
Against PeftCD-SAM2-LoRA, the corresponding gains are
6.26 and 0.88 percentage points. The larger gain in object F1
indicates that the methods differ most in how often they recover
a valid match. The lowest competing area error is
312.78~$\mathrm{px}^2$ for ChangeMamba. ORBIT-Mamba reduces
this to 184.80~$\mathrm{px}^2$, a 40.9\% reduction.

On LEVIR-CD+, object F1 increases from 73.43\% for
PeftCD-SAM2-LoRA to 75.69\% for ORBIT-Mamba, and matched-object
IoU increases from 84.24\% to 84.66\%. The mean absolute area
error falls from 500.57~$\mathrm{px}^2$ for SAM-Mamba, the lowest
competing error, to 405.07~$\mathrm{px}^2$ for ORBIT-Mamba
(19.1\%). Thus, the close BF1-C scores on LEVIR-CD+ coexist
with measurable differences in the recovery of individual
components and the total area mapped per tile.

\begin{figure}[!t]
    \centering
    \includegraphics[width=\columnwidth]{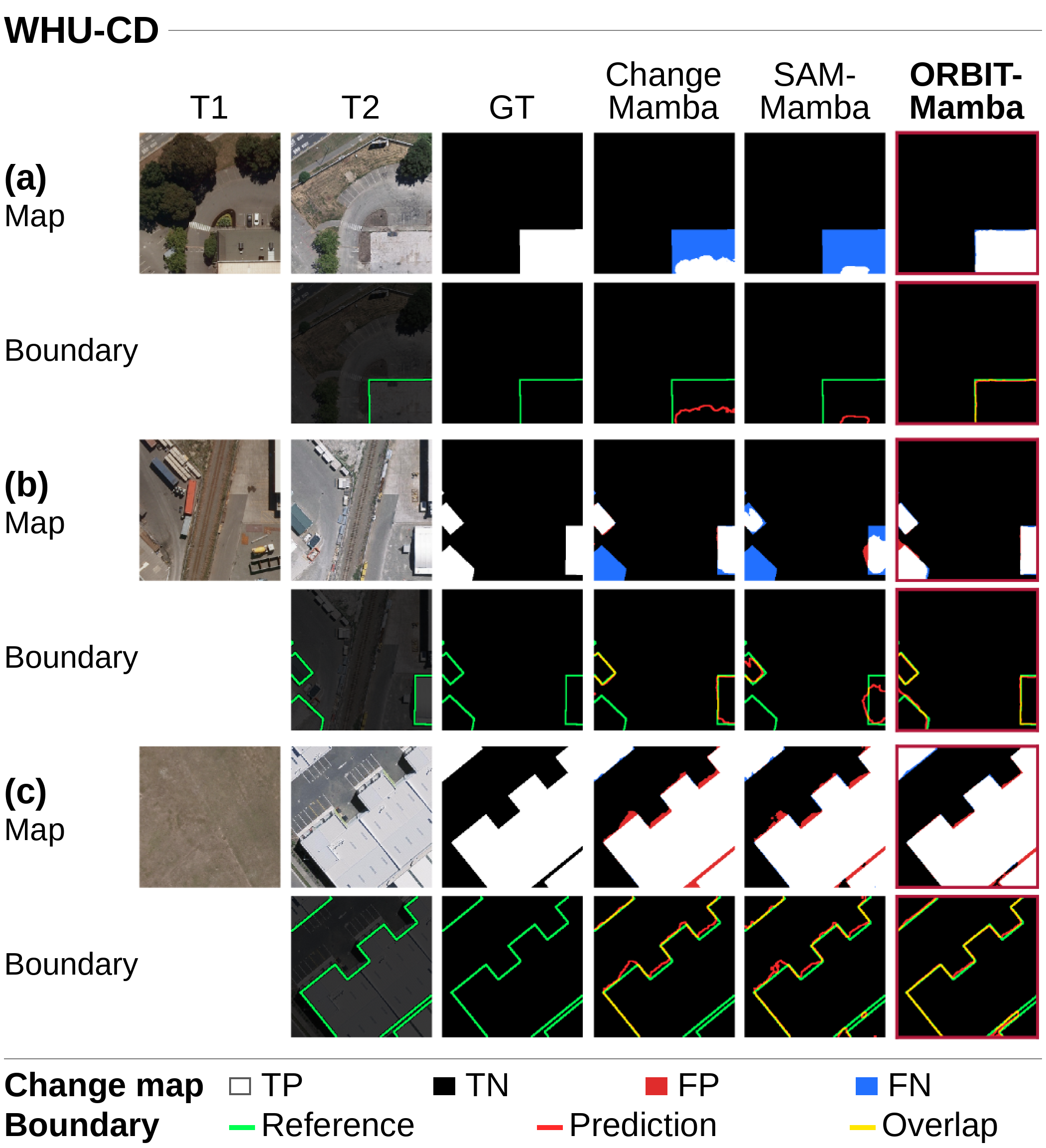}
    \caption{Qualitative comparison of ChangeMamba, SAM-Mamba, and
    ORBIT-Mamba on three WHU-CD image pairs (a)--(c). For each pair,
    the upper row shows the two input images, the ground-truth change
    mask, and the prediction error maps. White, black, red, and blue
    denote true-positive, true-negative, false-positive, and
    false-negative pixels, respectively. The lower row compares
    reference contours (green) with predicted contours (red), with
    their overlap shown in yellow.}
    \label{fig:qual_whu_levir}
\end{figure}
\begin{figure*}[!t]
    \centering
    \includegraphics[
        width=\textwidth,
        height=\dimexpr\textheight-9\baselineskip\relax,
        keepaspectratio
    ]{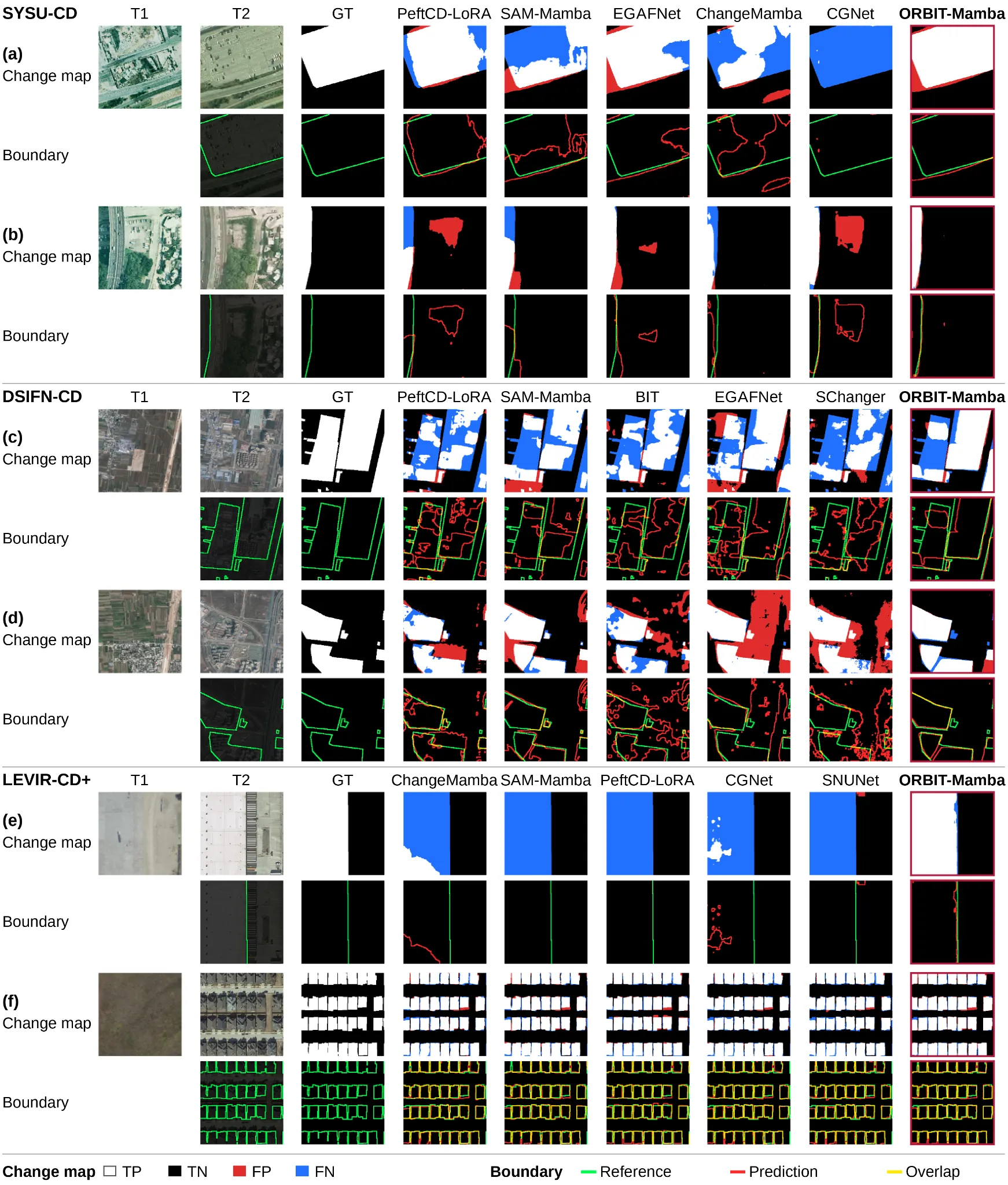}
    \caption{Qualitative comparison of ORBIT-Mamba with five baselines
    per dataset on SYSU-CD (a)--(b), DSIFN-CD (c)--(d), and LEVIR-CD+
    (e)--(f). For each image pair, the upper row shows the two input
    images, the ground-truth change mask, and the prediction error maps.
    White, black, red, and blue denote true-positive, true-negative,
    false-positive, and false-negative pixels, respectively. The lower
    row shows reference contours in green, predicted contours in red,
    and their overlap in yellow. The examples illustrate differences
    in changed-region coverage, false detections in unchanged areas,
    and boundary alignment.}
    \label{fig:qual_dsifn_sysu}
    \label{fig:qual_landcover}
\end{figure*}

\subsection{Qualitative Analysis}
\label{subsec:qualitative}

Figures~\ref{fig:qual_whu_levir} and~\ref{fig:qual_dsifn_sysu}
pair pixel error maps with contour overlays. On WHU-CD, the change in the lower right of
Fig.~\ref{fig:qual_whu_levir}(a) reaches the tile boundary.
ORBIT-Mamba recovers the rectangular extent, including the
upper horizontal edge. Panel~(b) shows separate components
along opposite sides of the tile. In panel~(c), the contour
overlay reveals how closely the prediction follows the recesses
in the oblique building outline.

On SYSU-CD, Fig.~\ref{fig:qual_dsifn_sysu}(a) shows the long
sloping boundary of a large change. In panel~(b), ORBIT-Mamba
retains the narrow region on the left while avoiding the large
isolated responses visible in several comparison maps. On
DSIFN-CD, panels~(c) and~(d) show adjacent regions separated
by narrow gaps. The overlays reveal residual displacement along
individual edges even where the main regions are recovered.
The LEVIR-CD+ examples contrast a single extended change in
panel~(e) with rows of small structures in panel~(f), where
maintaining separation between neighboring predictions affects
the object count.

\begin{table*}[!t]
\centering
\caption{Performance of all 49 Region and Boundary temporal
operator combinations on DSIFN-CD. Each cell reports F1
and BF1 (\%) on the validation (V) and held-out test (T)
splits, averaged over three independent seeds. Bold values
indicate the configuration selected using validation F1.
Operator abbreviations are defined in
Table~\ref{tab:temporal_operators}.}
\label{tab:all_operator_configs}

\scriptsize
\setlength{\tabcolsep}{3pt}
\renewcommand{\arraystretch}{1.12}

\begin{tabular*}{\textwidth}
{@{\extracolsep{\fill}}llccccccc@{}}
\toprule
& &
\multicolumn{7}{c}{Boundary operator} \\
\cmidrule(lr){3-9}
Region & Split
& AD & FP & SD & FA & AS & FS & FULL \\
\midrule

AD & V
& 92.77 / 72.62
& 92.88 / 72.27
& 92.88 / 72.40
& 93.12 / 73.14
& 92.88 / 73.07
& 92.63 / 71.66
& 92.76 / 72.42 \\

& T
& 64.48 / 30.65
& 71.32 / 32.83
& 65.31 / 31.56
& 68.35 / 33.59
& 67.60 / 33.09
& 63.22 / 31.84
& 66.34 / 32.41 \\

\addlinespace[2pt]

FP & V
& 92.52 / 71.42
& 92.63 / 72.95
& 92.63 / 72.40
& 92.61 / 72.42
& 92.48 / 72.02
& 92.65 / 72.34
& 92.77 / 72.57 \\

& T
& 70.33 / 36.36
& 68.66 / 34.76
& 70.85 / 34.67
& 69.50 / 35.38
& 63.58 / 35.49
& 69.19 / 38.60
& 68.19 / 35.70 \\

\addlinespace[2pt]

SD & V
& 92.09 / 70.58
& 92.54 / 71.75
& 92.44 / 71.50
& 92.59 / 71.19
& 92.35 / 70.07
& 92.67 / 71.34
& 92.60 / 71.51 \\

& T
& 58.76 / 34.35
& 56.17 / 31.31
& 58.01 / 32.36
& 65.46 / 34.45
& 62.51 / 33.25
& 56.47 / 31.55
& 64.69 / 35.88 \\

\addlinespace[2pt]

FA & V
& 93.23 / 73.68
& 93.08 / 74.06
& 93.03 / 73.25
& 93.21 / 74.30
& 92.91 / 73.04
& 92.92 / 73.73
& 93.17 / 74.00 \\

& T
& 71.43 / 34.74
& 68.16 / 32.69
& 70.88 / 36.50
& 69.63 / 36.44
& 69.31 / 32.49
& 69.66 / 36.75
& 69.21 / 31.01 \\

\addlinespace[2pt]

AS & V
& 92.86 / 73.08
& 93.06 / 73.58
& 92.95 / 73.07
& 93.01 / 73.16
& 93.17 / 73.78
& 92.90 / 72.58
& 92.89 / 73.27 \\

& T
& 63.29 / 31.83
& 64.20 / 29.94
& 62.78 / 30.57
& 60.11 / 30.61
& 62.06 / 34.03
& 59.03 / 31.72
& 68.90 / 32.26 \\

\addlinespace[2pt]

FS & V
& 92.82 / 73.13
& 92.85 / 73.20
& 92.56 / 72.02
& 92.44 / 71.86
& 92.84 / 72.97
& 92.39 / 71.85
& 92.86 / 73.46 \\

& T
& 67.93 / 32.05
& 65.77 / 35.15
& 65.76 / 33.22
& 67.81 / 32.64
& 67.75 / 36.32
& 68.97 / 34.22
& 69.80 / 38.97 \\

\addlinespace[2pt]

FULL & V
& 93.13 / 73.72
& 92.76 / 74.03
& 92.92 / 73.45
& 93.17 / 74.47
& \textbf{93.32 / 74.28}
& 92.92 / 73.36
& 93.04 / 73.99 \\

& T
& 68.42 / 33.61
& 69.36 / 35.07
& 69.01 / 33.38
& 68.18 / 33.96
& \textbf{70.56 / 37.15}
& 69.91 / 33.75
& 66.74 / 32.71 \\

\bottomrule
\end{tabular*}
\end{table*}

\begin{figure*}[!t]
    \centering
    \includegraphics[width=\textwidth]{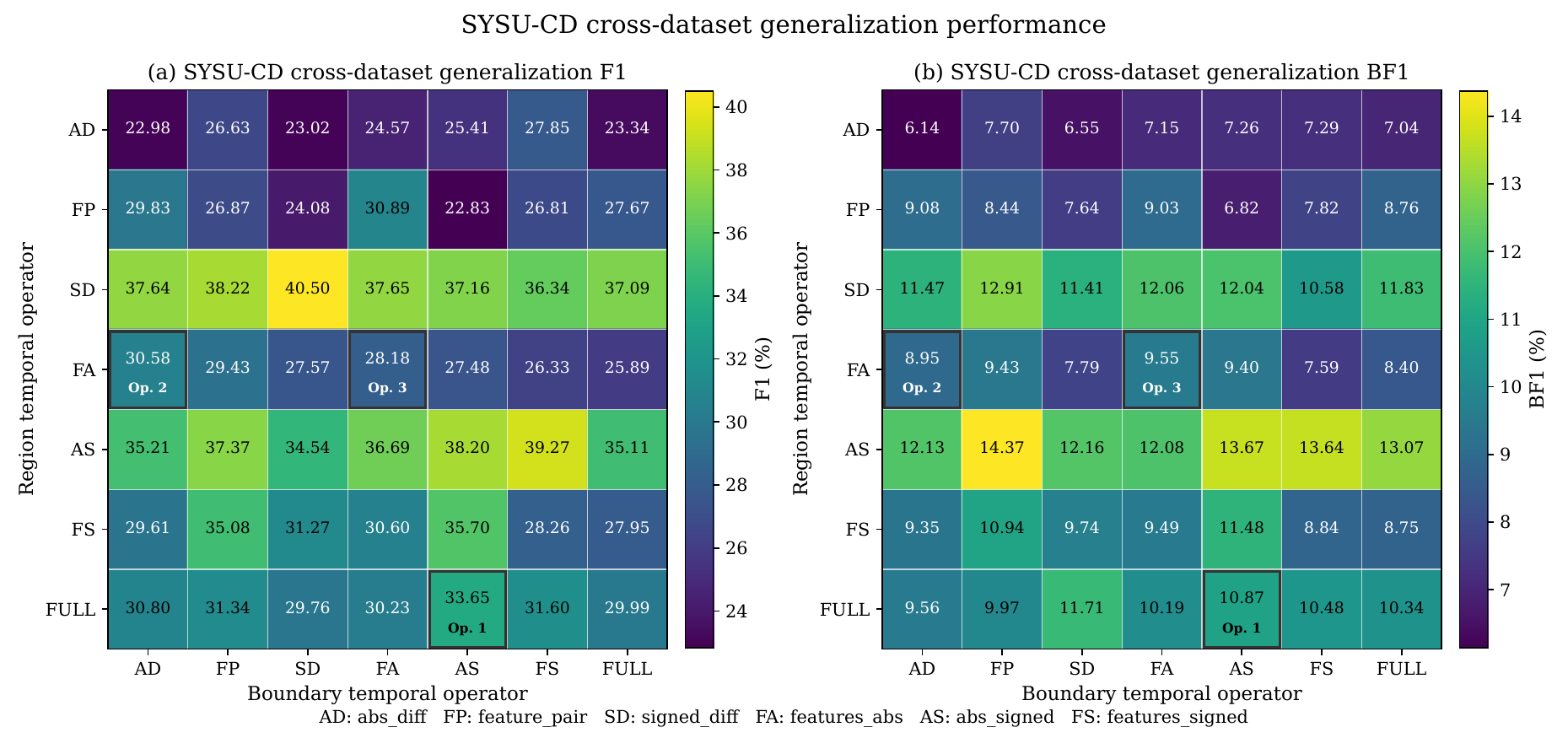}
    \caption{SYSU-CD cross-dataset generalization F1 and BF1 (\%) for all 49 operator combinations using models trained on DSIFN-CD under a source-only transfer protocol. The paired presentation facilitates comparison between change-region accuracy and boundary localization on the same target dataset.}
    \label{fig:sysu_cdg_f1_bf1}
\end{figure*}

\begin{figure*}[!t]
    \centering
    \includegraphics[width=\textwidth]{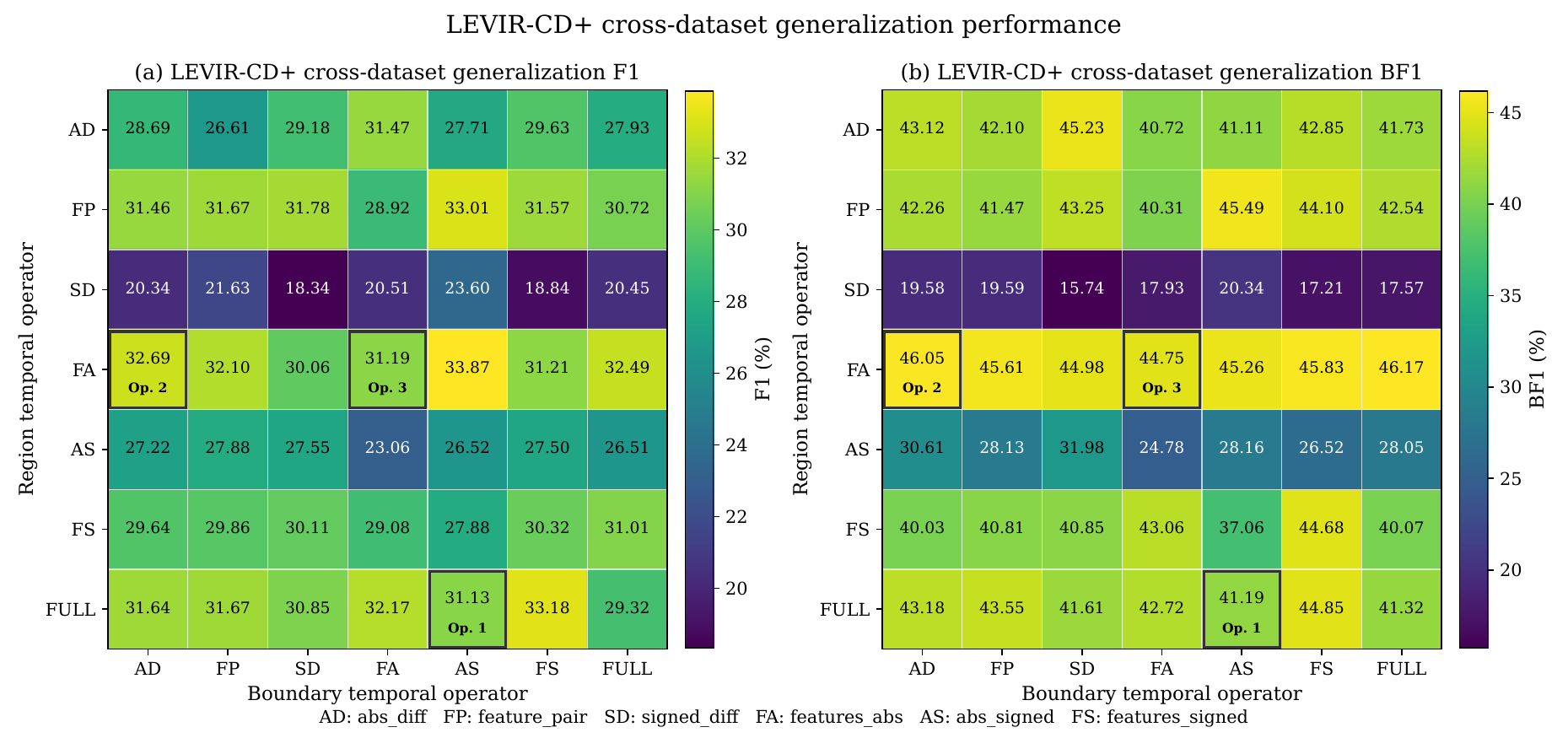}
    \caption{LEVIR-CD+ cross-dataset generalization F1 and BF1 (\%) for all 49 operator combinations using models trained on DSIFN-CD under a source-only transfer protocol. The paired presentation highlights how the operator ranking differs between region-based and boundary-based evaluation metrics.}
    \label{fig:levir_cdg_f1_bf1}
\end{figure*}

\subsection{Region--Boundary Temporal Operator Analysis}
\label{sec:operator_analysis}

\subsubsection{Factorial design and selection}
We cross the seven Region operators with the seven Boundary
operators in Table~\ref{tab:temporal_operators}. We hold the
encoder, D-RBM design, WARF-FPN, training schedule, and losses
fixed. Each input projection accommodates the width of its
descriptor. The seven diagonal configurations use the same
descriptor in both streams with separate projection weights.
The other 42 configurations assign different descriptors.
We write the Region operator first in each pair.

Table~\ref{tab:all_operator_configs} shows that FULL/AS attains
the highest DSIFN-CD validation F1 (93.32\%) with 74.28\% BF1.
We use this pair throughout the main benchmark. Selecting by
validation BF1 alone would favor FULL/FA (74.47\%). On the
held-out city, the largest observed F1 and BF1 occur for FA/AD
(71.43\%) and FS/FULL (38.97\%), respectively. We use these
test maxima only to characterize how the rankings change across
splits and metrics.

\subsubsection{Variation across operators}
Let $y_{ij}$ denote the test score for Region operator $i$ and
Boundary operator $j$, with dots indicating averages over the
corresponding indices. For each metric, we decompose the variation
among the 49 cell means using
\[
\begin{aligned}
SS_T &= \sum_{i,j}(y_{ij}-\bar y_{\cdot\cdot})^2,\\
SS_R &= 7\sum_i(\bar y_{i\cdot}-\bar y_{\cdot\cdot})^2,\\
SS_B &= 7\sum_j(\bar y_{\cdot j}-\bar y_{\cdot\cdot})^2 .
\end{aligned}
\]
The Region share $SS_R/SS_T$ is 66.41\% for test F1 and
42.11\% for BF1. The corresponding Boundary shares $SS_B/SS_T$
are 3.29\% and 5.74\%. The residual includes interaction between
the operators and training variability retained in the cell
means. These descriptive shares quantify sensitivity to the
choice of descriptor while Boundary supervision is active.
The effect of allowing its gradients to update the encoder is
examined separately in Sec.~\ref{subsec:component_ablation}.

For the equivalent projection families in
Sec.~\ref{subsec:operator_conditioning}, we average the displayed
test scores over the seven Boundary operators. Mean F1 is
68.61\% for FP and 67.68\% for FS, and 69.75\% for FA and
68.88\% for FULL. In both comparisons, appending the signed
difference preserves the family of pointwise projections.
The observed differences are consistent with sensitivity to
parameterization and run-to-run variability.

\subsubsection{Source-only transfer}
Figures~\ref{fig:sysu_cdg_f1_bf1} and~\ref{fig:levir_cdg_f1_bf1}
show how the same DSIFN-CD models perform on two target datasets.
SD/SD achieves the highest F1 on SYSU-CD (40.50\%) and
18.34\% on LEVIR-CD+. FA/AS achieves the highest F1 on
LEVIR-CD+ (33.87\%) and 27.48\% on SYSU-CD. The reversal
illustrates the dependence of operator rankings on the target
domain. With the validation-selected FULL/AS pair, transfer F1
is 33.65\% on SYSU-CD and 31.13\% on LEVIR-CD+. These values
measure transfer with a fixed source threshold. The main
benchmark uses training and validation data from each dataset.

\subsubsection{Retrospective ranking}
We summarize relative performance across the DSIFN-CD validation
and test splits and the two transfer targets. Within each
evaluation setting $d$ and metric $m$, we assign configuration
$k$ an ascending rank $r_{k,d,m}$ from 1 to 49, averaging tied
ranks. For a set $\mathcal{C}_u$ of setting--metric pairs, the
normalized score is
\begin{equation}
S_u(k)=\frac{100}{|\mathcal{C}_u|}
\sum_{(d,m)\in\mathcal{C}_u}\frac{r_{k,d,m}-1}{48},
\label{eq:operator_application_score}
\end{equation}
Table~\ref{tab:operator_usecases} identifies FA/AD for F1 and
FA/FA for BF1 across the four settings. FULL/FS ranks first
when both metrics are averaged over the two transfer targets.
FULL/AS has the highest mean normalized rank across all eight
setting--metric pairs (78.65 on a 0--100 scale). This summary
uses test and transfer results and serves only to compare
rankings after evaluation.

\subsection{Ablation of the WARF-FPN Decoder}
\label{subsec:decoder_ablation}

\begin{table*}[!t]
\centering
\caption{Application-specific Region and Boundary operator
pairs identified through retrospective ranking of all 49
configurations. Each evaluation cell reports F1/BF1 (\%).
Region accuracy uses F1 across all four sources, while
Boundary accuracy uses BF1. Cross-dataset performance
uses both metrics on SYSU-CD and LEVIR-CD+ transfer,
and overall performance uses both metrics across all
four sources. Scores are normalized percentile rankings,
not prediction accuracies.}
\label{tab:operator_usecases}

\scriptsize
\setlength{\tabcolsep}{3pt}
\renewcommand{\arraystretch}{1.15}

\begin{tabular*}{\textwidth}
{@{\extracolsep{\fill}}llccccc@{}}
\toprule
& &
\multicolumn{2}{c}{DSIFN-CD} &
\multicolumn{2}{c}{Source-only transfer} &
\\
\cmidrule(lr){3-4}
\cmidrule(lr){5-6}
Application & Region/Boundary
& Validation & Test
& SYSU-CD & LEVIR-CD+
& Score \\
\midrule

Region accuracy & FA/AD
& 93.23/73.68
& 71.43/34.74
& 30.58/8.95
& 32.69/46.05
& 85.94 \\

Boundary accuracy & FA/FA
& 93.21/74.30
& 69.63/36.44
& 28.18/9.55
& 31.19/44.75
& 79.69 \\

Cross-dataset transfer & FULL/FS
& 92.92/73.36
& 69.91/33.75
& 31.60/10.48
& 33.18/44.85
& 77.08 \\

Overall balanced & FULL/AS
& 93.32/74.28
& 70.56/37.15
& 33.65/10.87
& 31.13/41.19
& 78.65 \\

\bottomrule
\end{tabular*}
\end{table*}

\begin{table}[!t]
\centering
\caption{Ablation of the WARF-FPN decoder on the DSIFN-CD
validation and test splits. MRF denotes multiple receptive
field processing, ARF denotes adaptive receptive field
weighting, WF denotes weighted pyramid fusion, and DS
denotes deep supervision.}
\label{tab:decoder_ablation}
\scriptsize
\setlength{\tabcolsep}{2.3pt}
\renewcommand{\arraystretch}{1.1}
\begin{tabular}{@{}llccccrrrr@{}}
\toprule
& & & & & &
\multicolumn{2}{c}{Validation} &
\multicolumn{2}{c}{Test} \\
\cmidrule(lr){7-8}
\cmidrule(l){9-10}
Var. & Decoder & MRF & ARF & WF & DS
& F1 & BF1 & F1 & BF1 \\
\midrule
D0 & FPN
& -- & -- & -- & --
& 93.09 & 74.23 & 67.10 & 33.27 \\

D1 & MRF
& \checkmark & -- & -- & --
& 93.19 & 74.21 & 68.71 & 33.83 \\

D2 & ARF
& \checkmark & \checkmark & -- & --
& 93.01 & 73.32 & 69.48 & 34.53 \\

D3 & Weighted FPN
& -- & -- & \checkmark & --
& 93.05 & 73.57 & 70.05 & 35.16 \\

D4 & WARF-FPN
& \checkmark & \checkmark & \checkmark & --
& 93.23 & \textbf{74.85} & 70.12 & 35.38 \\

D5 & WARF-FPN + DS
& \checkmark & \checkmark & \checkmark & \checkmark
& \textbf{93.32} & 74.28
& \textbf{70.56} & \textbf{37.15} \\
\bottomrule
\end{tabular}
\end{table}

Table~\ref{tab:decoder_ablation} separates adaptation within
each pyramid level from weighting across levels. We keep the
encoder and temporal operators fixed throughout this DSIFN-CD
study. Starting from a conventional FPN
(D0)~\cite{lin2017fpn}, D1 introduces multiple receptive fields
(MRF) through parallel dilated convolutions~\cite{chen2017deeplabv3}.
Test F1 increases from 67.10\% to 68.71\%. Input-adaptive
receptive-field weighting (ARF) in D2 raises F1 to 69.48\%
and BF1 to 34.53\%.

A separate comparison adds weighted top-down fusion
(WF)~\cite{tan2020efficientdet} directly to D0. This variant
(D3) reaches 70.05\% F1 and 35.16\% BF1. Combining WF with
MRF and ARF in D4 yields 70.12\% F1 and 35.38\% BF1.
The incremental F1 gain from adding MRF and ARF is thus
2.38 points with conventional fusion and 0.07 points with
weighted fusion. The benefit of receptive-field adaptation
depends on the fusion rule.

Adding deep supervision (DS) to D4 gives D5. The four side
heads raise test F1 by 0.44 points and BF1 by 1.77 points,
bringing the total gains over D0 to 3.46 and 3.88 points.
D4 has the highest validation BF1 (74.85\%), while D5 has the
highest validation F1 (93.32\%) and the highest test scores
for both metrics.

\subsection{Component Analysis and Structural Supervision}
\label{subsec:component_ablation}

\begin{table}[!t]
\centering
\caption{Component ablation of ORBIT-Mamba on the DSIFN-CD
validation and test splits. WARF denotes WARF-FPN, Full
denotes the complete temporal representation, R-Mod denotes
Region D-RBM, Bnd. denotes auxiliary Boundary supervision,
and Grad. indicates Boundary gradient propagation to the
shared encoder. Params denotes the training-graph parameter
count in millions (M).}
\label{tab:component_ablation}
\scriptsize
\setlength{\tabcolsep}{1.7pt}
\renewcommand{\arraystretch}{1.1}
\begin{tabular}{@{}lccccc r rrrr@{}}
\toprule
& & & & & & &
\multicolumn{2}{c}{Validation} &
\multicolumn{2}{c}{Test} \\
\cmidrule(lr){8-9}
\cmidrule(l){10-11}
Var. & WARF & Full & R-Mod & Bnd. & Grad.
& Params & F1 & BF1 & F1 & BF1 \\
\midrule
B0 & -- & -- & -- & -- & --
& 53.40 & 92.53 & 71.69 & 63.57 & 30.21 \\

B1 & \checkmark & -- & -- & -- & --
& 55.42 & 92.63 & 71.61 & 64.37 & 31.70 \\

B2 & \checkmark & \checkmark & -- & -- & --
& 56.25 & 92.84 & 73.34 & 66.37 & 33.37 \\

B3 & \checkmark & \checkmark & \checkmark & -- & --
& 56.48 & 92.85 & 72.72 & 69.27 & 33.75 \\

B4 & \checkmark & \checkmark & \checkmark & \checkmark & --
& 57.44 & 92.91 & 72.53 & 70.40 & 35.47 \\

B5 & \checkmark & \checkmark & \checkmark & \checkmark
& \checkmark
& 57.44 & \textbf{93.32} & \textbf{74.28}
& \textbf{70.56} & \textbf{37.15} \\
\bottomrule
\end{tabular}
\end{table}

\subsubsection{Cumulative component analysis}
Table~\ref{tab:component_ablation} traces the construction of
ORBIT-Mamba with a common VMamba-S encoder. Starting with
absolute differencing and a conventional FPN (B0), adding
WARF-FPN (B1) raises DSIFN-CD test F1 from 63.57\% to 64.37\%.
Introducing FULL as the Region input (B2) raises F1 to 66.37\%,
and Region D-RBM (B3) raises it to 69.27\%. The B2--B3 step
gives the largest successive F1 increase, 2.90 points.

B4 adds the auxiliary Boundary pathway with detached encoder
features. B5 connects the Boundary loss to the encoder. Across
the complete sequence, F1 rises from 63.57\% to 70.56\% and
BF1 from 30.21\% to 37.15\%. The cumulative series describes
the performance of successive configurations. We use the
separate matched runs below to estimate the effect of the
gradient connection.

\subsubsection{Matched gradient comparison}
We apply the three controls defined in
Sec.~\ref{subsec:boundary_supervision} using three matched
seeds. G0 sets $\lambda_B=0$, G1 trains the auxiliary stream
with detached inputs, and G2 allows its gradients to reach the
shared encoder. All three use the same Region inference graph.
We exclude auxiliary-only parameters from the gradient norm
used to clip the deployed pathway. A fixed-input FP32 check
confirms zero contributions from the weighted Boundary loss to
the encoder gradient in G0 and G1 and a nonzero contribution
in G2.

\begin{table}[t]
\centering
\caption{Effect of encoder-directed Boundary supervision on DSIFN-CD. Results are means across three matched seeds. Bnd. denotes auxiliary Boundary supervision and Grad. denotes Boundary gradient propagation to the shared encoder.}
\label{tab:gradient_control}
\footnotesize
\setlength{\tabcolsep}{3pt}
\renewcommand{\arraystretch}{1.10}
\begin{tabular*}{\columnwidth}{@{\extracolsep{\fill}}llccrr@{}}
\toprule
& & \multicolumn{2}{c}{Supervision} & \multicolumn{2}{c}{Test (\%)} \\
\cmidrule(lr){3-4}\cmidrule(l){5-6}
Var. & Configuration & Bnd. & Grad. & \multicolumn{1}{c}{F1} & \multicolumn{1}{c}{BF1@2} \\
\midrule
G0 & Inactive & -- & -- & 69.03 & 34.81 \\
G1 & Detached & \checkmark & -- & 69.17 & 35.07 \\
G2 & Connected & \checkmark & \checkmark & \textbf{70.56} & \textbf{37.15} \\
\bottomrule
\end{tabular*}
\end{table}

Table~\ref{tab:gradient_control} shows that training the detached
stream (G1) changes mean F1 by 0.14 points and BF1 by 0.26
points relative to G0. Connecting the gradient (G2) raises
mean F1 from 69.17\% to 70.56\% and BF1 from 35.07\% to
37.15\%. Both scores increase for each of the three matched
seeds. The mean gains of 1.39 points in F1 and 2.08 points
in BF1 occur with the same auxiliary target and the same
deployed architecture. This comparison supports the role of
structural gradients in learning encoder features used by the
Region decoder.

\subsection{Boundary Loss Weight Sensitivity}
\label{subsec:boundary_weight_sensitivity}

\begin{table}[!t]
\centering

\caption{Sensitivity of ORBIT-Mamba to the auxiliary
Boundary loss weight $\lambda_B$ on DSIFN-CD.
Results are averaged over three seeds.
All metrics are reported in percentages.
The best, second-best, and third-best results are
highlighted in \first{red}, \second{blue}, and
\third{green}, respectively.}

\label{tab:boundary_weight_sensitivity}

\footnotesize
\setlength{\tabcolsep}{5pt}
\renewcommand{\arraystretch}{1.10}

\begin{adjustbox}{max width=\columnwidth}
\begin{tabular}{@{}crrr@{}}

\toprule

Boundary weight
& \multicolumn{3}{c}{Test (\%)} \\

\cmidrule(l){2-4}

$\lambda_B$
& F1 $\uparrow$
& IoU $\uparrow$
& BF1@2 $\uparrow$ \\

\midrule

0.000
& \second{69.03}
& \second{52.71}
& 34.81 \\

0.010
& 68.83
& 52.50
& 35.75 \\

0.025
& 68.73
& 52.38
& 35.65 \\

\textbf{0.050}
& \first{70.56}
& \first{54.51}
& \first{37.15} \\

0.100
& 68.43
& 52.04
& 35.94 \\

0.200
& \third{68.99}
& \third{52.70}
& \second{36.62} \\

0.500
& 68.91
& 52.58
& \third{35.98} \\

\bottomrule

\end{tabular}
\end{adjustbox}
\end{table}
\begin{figure}[!t]
\centering
\includegraphics[width=\columnwidth]{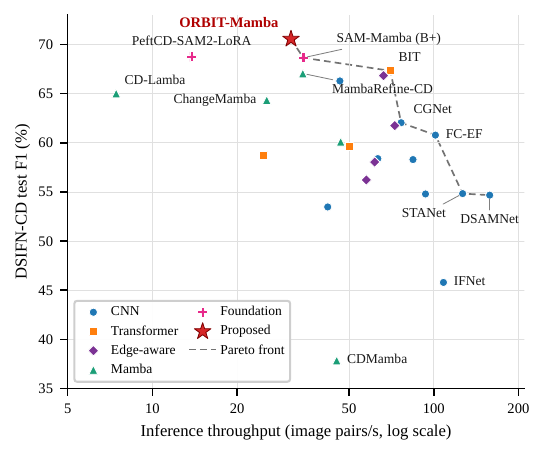}
\caption{DSIFN-CD test F1 versus batch-1 inference throughput for all 25
methods in Table~\ref{tab:acc_three} ($256\times256$ inputs, FP32, one RTX
6000 Ada GPU; logarithmic horizontal axis). The dashed line joins the
Pareto-optimal methods, for which no other method is both faster and more
accurate. Only Pareto-optimal and selected methods are labelled.}
\label{fig:f1_vs_fps}
\end{figure}

Table~\ref{tab:boundary_weight_sensitivity} compares seven
values of $\lambda_B$ in \eqref{eq:total_loss} on DSIFN-CD.
All six positive weights yield a higher mean test BF1 than
the inactive setting (34.81\%). At $\lambda_B=0.05$, F1
reaches 70.56\% and BF1 reaches 37.15\%, gains of 1.53 and
2.34 points over the inactive setting. At $\lambda_B=0.20$,
BF1 remains at 36.62\% while F1 is 68.99\%, close to the
inactive F1 of 69.03\%. Among the tested settings, 0.05
gives the highest mean score on both measures. The sweep
shows that the two metrics respond differently to the
strength of structural supervision.

\subsection{Computational Complexity and Efficiency}
\label{subsec:complexity}

We profile inference on one RTX 6000 Ada GPU in FP32 eager
mode with a batch of one $256\times256$ image pair.
The 57.44 million parameters listed for ORBIT-Mamba in
Table~\ref{tab:acc_three} include the training heads. Removing
the Boundary stream and the four side heads leaves 56.48
million deployed parameters. The Region stream produces the
final mask in a single forward pass.

ORBIT-Mamba processes 31.11 image pairs per second with
291.0~MiB of peak inference memory. Under the same protocol,
ChangeMamba processes 25.5 pairs per second with 385.5~MiB
of peak memory. These measurements correspond to 22.0\%
higher throughput and 24.5\% lower peak memory for ORBIT-Mamba.
Figure~\ref{fig:f1_vs_fps} places this operating point on the
DSIFN-CD F1--throughput Pareto frontier of the evaluated
methods.

The operator and gradient experiments together explain why
the Boundary stream can matter even when its input accounts
for a small share of the observed variation. The operator
grid varies the descriptor while retaining the structural
objective. The matched comparison holds both descriptors
fixed and changes whether that objective updates the encoder.
The latter change improves contour agreement for all three
seeds without altering the deployed Region architecture.
\section{Conclusion}
\label{sec:conclusion}

ORBIT-Mamba uses independently selected temporal operators
for region recognition and boundary localization in binary
change detection. Across 49 operator pairs on DSIFN-CD, the
Region operator accounted for 66.41\% of the variation in test
F1, compared with 3.29\% for the Boundary operator. With both
operators fixed, allowing the Boundary loss to update the
shared encoder improved mean F1 by 1.39 percentage points
and mean boundary F1 (BF1) by 2.08 percentage points over
detached supervision across three matched seeds.

ORBIT-Mamba achieved the highest image-averaged BF1 on all
four benchmarks and the highest changed-class F1 on three.
On WHU-CD, it achieved 85.14\% object-level F1 and reduced
the mean absolute error in changed area per tile by 40.9\%
relative to ChangeMamba, the strongest competitor on this
measure. These results show that supervising the shared encoder
with boundary targets during training can improve the contours
of the final change mask without a boundary refinement step
at inference.

\bibliographystyle{IEEEtran}
\bibliography{references}

\end{document}